\documentclass[pdflatex,sn-mathphys-num]{sn-jnl}

\usepackage{graphicx}%
\usepackage{multirow}%
\usepackage{amsmath,amssymb,amsfonts}%
\usepackage{amsthm}%
\usepackage{mathrsfs}%
\usepackage[title]{appendix}%
\usepackage{xcolor}%
\usepackage{textcomp}%
\usepackage{manyfoot}%
\usepackage{booktabs}%
\usepackage{algorithm}%
\usepackage{algorithmicx}%
\usepackage{algpseudocode}%
\usepackage{listings}%

\theoremstyle{thmstyleone}%
\newtheorem{theorem}{Theorem}%
\newtheorem{proposition}[theorem]{Proposition}%
\newtheorem{lemma}[theorem]{Lemma}

\theoremstyle{thmstyletwo}%
\newtheorem{remark}{Remark}%

\theoremstyle{thmstylethree}%
\newtheorem{definition}{Definition}%

\begin{document}

\title[Article Title]{SuccinctSortedArray: A Magnitude-Adaptive Data Structure for Large Arrays of Variable-Width Integers}

\author*[1]{\fnm{Carolina} \sur{Obreque}}\email{carolina.obreque@alumnos.uach.cl}
\author[1]{\fnm{Héctor} \sur{Ferrada}}\email{hferrada@inf.uach.cl}
\author[1]{\fnm{Cristóbal A.} \sur{Navarro}}\email{cnavarro@inf.uach.cl}

\affil*[1]{\orgdiv{Instituto de Informática}, \orgname{Universidad Austral de Chile}, \orgaddress{\city{Valdivia}, \state{Región de los Ríos}, \country{Chile}}}

\abstract{Conventional fixed-width arrays store all elements using the bit width required by the largest value, wasting space under heterogeneous distributions such as Pareto or lognormal. We present \textbf{SuccinctSortedArray}, a dynamic sorted structure for unsigned integers of up to 256 bits, built from an unsorted array and storing each value using only the required bytes. Elements are grouped into equal-byte-width buckets, divided into bounded-size partitions with slack, localizing data movement during updates within a single partition. Construction with integrated sorting takes $\mathcal{O}(n\bar{w})$ time, where $\bar{w}$ is the average byte-width. Membership queries take $\mathcal{O}(\log n_b)$ time for bucket size $n_b$. Indexed access takes $\mathcal{O}(1)$ time with an up-to-date jump table and $\mathcal{O}(\log(n_b/P))$ otherwise. Updates take $\mathcal{O}(\log n_b + P + n_b/P^2)$ amortized time for partition size $P$, yielding $\mathcal{O}(\sqrt{n_b})$ for $P=\Theta(\sqrt{n_b})$. For 8-byte values (64 bits), our structure uses 75\% less memory than a fixed-width vector under Pareto. Despite supporting updates, it uses less memory than the static compressed representations \texttt{sdsl::dac\_vector} and \texttt{sdsl::vlc\_vector} from $n=2^{18}$ onward across four distributions (Pareto, max skewed, byte-uniform, and fully uniform). At $n=2^{23}$, insertions and deletions cost 0.03--0.14\% of those of a sorted \texttt{std::vector} and are comparable to \texttt{std::multiset}: up to $2.4\times$ faster under skewed distributions and at most 14\% slower under uniform ones. Indexed access is $5$--$23\times$ slower than plain-array access. Under Pareto, construction is up to $5\times$ faster than \texttt{pdqsort} for 24- and 32-byte values; specialized sorters are faster in most configurations for 8- and 16-byte values.}

\keywords{succinct data structures, variable-width integers, dynamic sorted arrays, partitioned arrays, integer compression, long-integer sorting}

\maketitle

\section{Introduction}\label{sec1}

Many applications store, sort and index large collections of wide unsigned integers: cryptographic hash digests used as keys (256 bits for SHA-256~\cite{FIPS180-4}), 128-bit identifiers such as IPv6 addresses~\cite{RFC4291} and UUIDs~\cite{RFC9562}, multi-precision integers in public-key cryptography~\cite{Menezes1997}, and the 256-bit words of blockchain virtual machines~\cite{Wood2014}. Such values can occupy up to 32 bytes.
The classical Word-RAM analysis of integer sorting assumes constant-time operations on $w$-bit words~\cite{FredmanWillard1993,Hagerup1998}. For values wider than a word this assumption no longer holds, and the number of bytes occupied by the collection becomes a dominant cost.

Arrays and most dynamic sorted structures store all elements with the width of the largest one. If the largest value needs 8 bytes, a value that fits in one byte still occupies 8, so seven of its bytes are zero padding; with 32-byte values the padding can reach 31 of 32 bytes. Under skewed distributions such as lognormal or Pareto most elements are small, and most of the allocated space is padding. Lower data density means worse cache utilization and more bytes moved by every operation, including sorting.

Keeping a dynamic array sorted also makes updates expensive, because an insertion or deletion shifts a range of neighboring elements. For wide integers each shifted element may occupy many bytes, so storing each value in fewer bytes reduces both the memory footprint and the volume of data moved per update.

Existing approaches address either compact representation or dynamic updates. Compressed integer representations reduce the space of static collections, while dynamic sorted structures support updates but store values at a fixed-width or pay a large per-element pointer overhead. Moreover, the compressed representations available in practice operate on 64-bit words and cannot store the 128- to 256-bit keys listed above. To address these limitations, we introduce SuccinctSortedArray, a compact dynamic data structure that maintains integers in sorted order while adapting storage to the byte-width of each value, supporting integers of up to 32 bytes. We use the word \emph{succinct} in a broad sense: in the technical sense, a succinct structure uses the information-theoretic minimum plus lower-order terms~\cite{Jacobson1989,Navarro2016}. Our structure stores each value in $\mathrm{bw}(x)$ bytes plus a constant fraction of slack and a sublinear amount of metadata (Theorem~\ref{thm:space}), so it is compact rather than succinct in that strict sense. 

\subsection{Related Work}\label{sec1.1}

\subsubsection*{Integer sorting}

Counting Sort and Radix Sort~\cite{Seward1954,Cormen2009,Knuth1998} use the binary representation of the keys to avoid the $\mathcal{O}(n\log n)$ lower bound of comparison sorting. For $w$-bit values, LSD Radix Sort with 8-bit digits performs $\lceil w/8\rceil$ passes, for a total of $\mathcal{O}(n\lceil w/8\rceil)$ time, so its cost grows with the maximum value width. Grouping keys by length before radix sorting is a classical technique for strings of varying
length~\cite{Aho1974,McIlroy1993}. Our construction applies the same idea to integers of different byte-widths and uses the resulting groups as the building blocks of a dynamic structure.

Stronger theoretical bounds hold under additional assumptions. In the Word-RAM model, Han and Thorup~\cite{Han2002} sort $n$ word-sized integers in $\mathcal{O}(n\sqrt{\log\log n})$ expected time and linear space. In the comparison model, for keys consisting of $k$ components compared lexicographically, Franceschini and Grossi~\cite{Franceschini2005} sort in $\mathcal{O}(nk + n\log n)$ time using $\mathcal{O}(1)$ auxiliary locations, which is optimal in both time and space. These results concern batch sorting and do not address the dynamic maintenance of a sorted collection whose elements occupy different amounts of space.

As practical baselines we use \texttt{pdqsort}~\cite{Peters2021}, \texttt{ips4o}~\cite{Axtmann2017} and \texttt{spreadsort}~\cite{Ross2002}. \texttt{pdqsort} is an adaptive comparison-based quicksort, \texttt{ips4o} is an in-place super-scalar samplesort with sequential and parallel variants, and \texttt{spreadsort} combines radix-based distribution with comparison sorting and adapts to the input distribution. All three sort fixed-width arrays in batch and do not maintain a sorted collection under updates.

\subsubsection*{Succinct integer representations}
Elias--Fano coding~\cite{Elias1974,Fano1971,Vigna2013} represents a monotone sequence of $n$ integers drawn from a universe $[0,u)$ in at most $2n + n\lceil\log(u/n)\rceil$ bits, within a small additive term of the information-theoretic lower bound. Each element is split into a fixed number of low bits, stored verbatim, and high bits, stored in unary; the encoding width therefore depends on the density $u/n$ of the sequence rather than on the magnitude of
individual values. In the Succinct Data Structure Library (SDSL)~\cite{Gog2014}, this representation is implemented as \texttt{sdsl::sd\_vector}, following Okanohara and Sadakane~\cite{Okanohara2007}. Standard Elias--Fano is static. Pibiri and Venturini~\cite{Pibiri2017} proposed a dynamic Elias--Fano representation supporting insertions and deletions; however, we are not aware of a maintained, general-purpose implementation suitable for direct experimental comparison.

Directly Addressable Codes (DACs)~\cite{Brisaboa2013} encode an arbitrary, not necessarily sorted, sequence of integers by splitting each value into fixed-size chunks and storing only as many chunks as the value requires, while still supporting direct access to any position. DACs are therefore the closest static analogue to per-value width adaptation, and are available in SDSL as \texttt{sdsl::dac\_vector}. SDSL also provides \texttt{sdsl::vlc\_vector}, which stores Elias $\gamma$- or $\delta$-codes together with sampled pointers to support random access. Other integer codes, including Rice coding, VByte, Simple9 and PForDelta~\cite{Navarro2016}, target compact representation and fast sequential or batch decoding. All of these are designed for static or append-only use and do not support general insertions and deletions efficiently.

Dynamic compressed representations have also been studied. Raman, Raman and Rao~\cite{Raman2001} introduced succinct dynamic arrays and partial-sum structures, and Navarro and Nekrich~\cite{NavarroNekrich2014} obtained optimal-time dynamic sequence representations in compressed space. On the practical side, the DYNAMIC library~\cite{Prezza2017} implements dynamic succinct bitvectors, including gap-encoded variants that can represent a sorted set of integers under insertions and deletions, and compact Fenwick trees~\cite{Marchini2020} support dynamic rank and select on bitvectors. These structures show that compression and dynamism can coexist. They target bit-level sequences or sets over machine-word universes, however, do not adapt the stored width to the byte-length of each value, and are not built directly from an unsorted input.

\subsubsection*{Dynamic sorted structures}

A sorted \texttt{std::vector} supports binary search in $\mathcal{O}(\log n)$, but insertion may require $\mathcal{O}(n)$ elements to be shifted. Packed Memory Arrays (PMAs)~\cite{Itai1981,Bender2000} distribute slack throughout the underlying array and reduce the number of element moves per insertion to $\mathcal{O}(\log^2 n)$ amortized; the adaptive PMA of Bender and Hu~\cite{Bender2006} improves this to $\mathcal{O}(\log n)$ for common insertion patterns such as sequential or hammer insertions. PMAs assume fixed-size elements, so they do not remove the padding caused by storing values of different lengths in a uniform representation.

Skip lists~\cite{Pugh1990} provide expected $\mathcal{O}(\log n)$ search and update operations through a probabilistic hierarchy of linked lists, at the cost of several pointers per element.

Balanced search trees such as red--black trees~\cite{Cormen2009}, which underlie typical implementations of \texttt{std::multiset}, provide $\mathcal{O}(\log n)$ dynamic operations but have a large per-element overhead. In the GNU libstdc++ implementation~\cite{libstdcxx}, each node stores three 8-byte pointers (parent, left, right) and a color field padded to 8 bytes, i.e., 32 bytes of overhead in addition to the stored value. For an 8-byte integer, a node thus occupies 40 bytes, five times the raw data size, before allocator overhead; see Br\"onnimann and Katajainen~\cite{Bronnimann2006} for an experimental study of red--black tree variants. B-trees~\cite{Bayer1972} improve cache locality by grouping several keys per node, and prefix B-trees~\cite{BayerUnterauer1977} compress the separator keys stored in internal nodes, but the keys stored in the leaves keep a fixed-width representation. One
bucket of our structure has a shape similar to a two-level B$^{+}$-tree: the partitions play the role of leaves and the array of partition maxima the role of the root. The differences are that our index is a flat array complemented by a Fenwick tree instead of a multi-level pointer-based tree, and that grouping by byte-width lets every partition store fixed-width values of exactly $b$ bytes, so that binary search inside a partition requires no decoding.

The Adaptive Radix Tree (ART)~\cite{Leis2013} reduces the memory overhead of conventional trees through adaptive node sizes, path compression and lazy expansion, and performs lookups and updates in $\mathcal{O}(k)$ time for $k$-byte keys, independently of $n$. Path compression can absorb leading zero bytes shared by many small keys, but leaves store full-length keys or tuple identifiers, inner nodes add per-node pointer overhead, and duplicate keys are not natively supported. ART is therefore not designed to minimize the number of bytes per stored value in a sorted multiset.

Our partitioning follows the square-root decomposition of tiered vectors~\cite{GoodrichKloss1999}. A tiered vector splits an array into $\Theta(\sqrt{n})$ blocks of size $\Theta(\sqrt{n})$; it supports access in $\mathcal{O}(1)$ time and insertions and deletions at arbitrary positions in $\mathcal{O}(\sqrt{n})$ time. Its $\ell$-level generalization supports updates in $\mathcal{O}(\ell n^{1/\ell})$ time, and Bille et al.~\cite{Bille2017} later engineered faster practical variants. Brodnik et al.~\cite{Brodnik1999} showed that $\Theta(\sqrt{n})$ extra space is necessary and sufficient for resizable arrays, again with blocks of size $\Theta(\sqrt{n})$. Tiered vectors, however, are rank-based sequences of fixed-width elements, whereas our partitions are ordered by value, grouped by byte-width, and store each element in $\mathrm{bw}(x)$ bytes.

\subsubsection*{Positioning}
Table~\ref{tab:comparison} compares existing approaches. The uncompressed structures in the upper part of the table handle keys of any fixed-width and support updates, but store every element at the maximum width. The compressed representations adapt the space to the data, but are static or restricted to machine-word universes. SuccinctSortedArray provides four properties together: construction from unsorted input with an integrated sort, storage adapted to the byte-width of each value, support for integers of up to 256 bits, and dynamic updates without global reconstruction. To our knowledge, no existing structure provides all four.

\begin{table}[ht]
\caption{Comparison of relevant structures and algorithms.}\label{tab:comparison}
\footnotesize\setlength{\tabcolsep}{3pt}
\begin{tabular*}{\textwidth}{@{\extracolsep\fill}lcccc}
\toprule
\textbf{Structure / Algorithm} & \textbf{Sorting} & \textbf{Compr.} & \textbf{$>$64-bit}\footnotemark[9] & \textbf{Update}\footnotemark[8] \\
\midrule
Sorting algorithms\footnotemark[1]                               & \checkmark & $-$ & \checkmark & $-$ \\
Sorted \texttt{std::vector}                                      & $\times$\footnotemark[2] & $\times$ & \checkmark & $\sim$ ($\mathcal{O}(n)$) \\
PMA~\cite{Itai1981,Bender2000,Bender2006}                        & $\times$\footnotemark[2] & $\times$ & \checkmark & \checkmark ($\mathcal{O}(\log^2 n)$ am.) \\
\texttt{std::multiset} (RB-tree)                                 & $\times$\footnotemark[2] & $\times$ & \checkmark & \checkmark ($\mathcal{O}(\log n)$) \\
B-trees~\cite{Bayer1972}                                         & $\times$\footnotemark[2] & $\times$ & \checkmark & \checkmark ($\mathcal{O}(\log_{B} n)$) \\
ART~\cite{Leis2013}                                              & $\times$\footnotemark[2] & $\sim$\footnotemark[3] & \checkmark & \checkmark ($\mathcal{O}(k)$) \\
Tiered vectors~\cite{GoodrichKloss1999}                          & $\times$\footnotemark[2] & $\times$ & \checkmark & \checkmark ($\mathcal{O}(\sqrt{n})$) \\
\midrule
\texttt{sdsl::dac\_vector}~\cite{Brisaboa2013,Gog2014}           & $\times$\footnotemark[5] & \checkmark & $\times$ & $\times$ \\
\texttt{sdsl::vlc\_vector}~\cite{Gog2014}                        & $\times$\footnotemark[5] & \checkmark & $\times$ & $\times$ \\
\texttt{sdsl::sd\_vector} (EF)~\cite{Okanohara2007,Vigna2013}    & $\times$\footnotemark[4] & \checkmark & $\times$ & $\times$ \\
Dynamic Elias--Fano~\cite{Pibiri2017}                            & $\times$\footnotemark[4] & \checkmark & $\times$ & $\sim$\footnotemark[6] \\
DYNAMIC (gap-encoded)~\cite{Prezza2017}                          & $\times$\footnotemark[2] & $\sim$\footnotemark[7] & $\times$ & \checkmark ($\mathcal{O}(\log n)$) \\
\midrule
\textbf{SuccinctSortedArray} (proposed)                                    & \checkmark & \checkmark & \checkmark & \checkmark ($\mathcal{O}(\sqrt{n_b})$) \\
\botrule
\end{tabular*}
\footnotetext{\checkmark~Supported. $\sim$~Partial/restricted. $\times$~Not supported. $-$~Not applicable. $k$: key length in bytes.}
\footnotetext[1]{Not data structures; included for comparison on the sorting axis.}
\footnotetext[2]{Order maintained via individual insertions, not an integrated construction-time sort.}
\footnotetext[3]{Prefix sharing through path compression only; leaves store full-length keys.}
\footnotetext[4]{Requires a pre-sorted (monotone) input sequence.}
\footnotetext[5]{Stores the sequence in the given order; does not sort.}
\footnotetext[6]{Supported in theory; no maintained public implementation known to us.}
\footnotetext[7]{Space depends on gap sizes, not on per-value width; restricted to machine-word universes.}
\footnotetext[8]{Bounds as reported in each source; they refer to different cost models: time, element moves (PMA) or block transfers (B-trees).}
\footnotetext[9]{Keys wider than a 64-bit machine word. For the compressed structures, this refers to the available implementations (SDSL, DYNAMIC) and, for dynamic Elias--Fano, to a universe of at most one machine word as assumed in its analysis.}
\end{table}

A natural alternative is to compose existing components, for instance a partitioned array or a B-tree whose blocks are encoded with DACs or VLC. Such a composition loses properties that our design keeps. With variable-length codes, reading the $i$-th value requires traversing several chunk levels (DACs) or decoding from a sampled position (VLC), so every probe of a binary search pays this cost, and inserting a value in the middle of a block requires re-encoding the rest of the block. Elias--Fano adapts to the density $u/n$ of the sequence rather than to the magnitude of each value, so a few large values increase the space of every element, and its dynamic variant has no maintained implementation. Section~\ref{sec3} explains how grouping elements by byte-width avoids these limitations.

\subsection{Our Results}\label{sec1.2}

We present SuccinctSortedArray and make the following contributions.
\begin{enumerate}
  \item A width-adaptive representation for unsigned integers of arbitrary fixed-width that groups elements into buckets of equal byte-width (Proposition~\ref{prop:preordering}) and sorts each bucket with an LSD Radix Sort restricted to its effective width. Our implementation supports integers of up to 256 bits; the design does not depend on this limit, and wider integers only require increasing $b_{\max}$. Construction therefore performs $\mathcal{O}(n\bar{w})$ element passes instead of $\mathcal{O}(n\,b_{\max})$ (Theorem~\ref{thm:construction}), and an element of a $b$-byte bucket is never moved using more than $b$ bytes (Section~\ref{sec3}).
  
  \item A partitioning scheme for each bucket, following the square-root decomposition of tiered vectors~\cite{GoodrichKloss1999}, that confines the data moved by an insertion or deletion to a single partition of size $\mathcal{O}(P)$. We prove a size invariant (Lemma~\ref{lem:size}) and amortized bounds for splits, merges and redistributions (Lemma~\ref{lem:splitting}). These give $\mathcal{O}(\log n_b)$ search (Theorem~\ref{thm:search}), $\mathcal{O}(1)$ indexed access once the jump table has been built (Theorem~\ref{thm:access}), and $\mathcal{O}(\log n_b + P + n_b/P^2)$ amortized update time (Theorem~\ref{thm:insertion}). We show that $P=\Theta(\sqrt{n_b})$ minimizes our worst-case update bound and $P=\Theta(n_b^{1/3})$ our amortized bound (Theorem~\ref{thm:optimal_p}).
  \item An experimental evaluation over four synthetic distributions and value widths from 8 to 32 bytes: 75\% less memory than a fixed-width vector under Pareto at 8 bytes (about 93\% at 32 bytes); less memory than static compressed baselines (8 bytes) from $n=2^{18}$; updates on a built structure at 0.03--0.14\% of the cost of a sorted \texttt{std::vector} at $n=2^{23}$; and up to $5\times$ faster construction for wide values under Pareto (Section~\ref{sec4}).
\end{enumerate}

Section~\ref{sec2} fixes notation and states the problem. Section~\ref{sec3} describes the structure and its analysis. Section~\ref{sec4} presents experiments, Section~\ref{sec5} discusses results and limitations, and Section~\ref{sec6} concludes.

\section{Preliminaries}\label{sec2}

\begin{definition}[Effective byte-width]
\label{def:eff_width}
For an unsigned integer $x \geq 0$,
\[
\mathrm{bw}(x) =
\begin{cases}
  1 & \text{if } x = 0,\\
  \bigl\lceil (\lfloor \log_2 x \rfloor + 1)/8 \bigr\rceil & \text{if } x > 0.
\end{cases}
\]
\end{definition}

For values of at most 256 bits, $\mathrm{bw}(x)$ is computed in $\mathcal{O}(1)$ time with a count-leading-zeros (\texttt{clz}) instruction on the most significant non-zero machine word.

\begin{definition}[Bucket]
\label{def:bucket}
$B_b = \{ x \in \mathcal{S} \mid \mathrm{bw}(x) = b \}$, where $\mathcal{S}$ is the stored multiset. For values of up to 256 bits, $1 \le b \le b_{\max} = 32$, so there are at most 32 non-empty buckets.
\end{definition}

\begin{definition}[Partition]
\label{def:partition}
Each bucket $B_b$ is stored as a sequence of $m_b$ \emph{partitions} $\Pi_0, \ldots, \Pi_{m_b-1}$. A partition stores its elements contiguously, each in exactly $b$ bytes, and keeps the fields \texttt{count} (number of elements), \texttt{capacity} (allocated slots, including slack), \texttt{width} ($=b$) and \texttt{max\_val} (largest element, used to skip partitions during search). Each bucket has a target partition size $P \ge 4$, fixed when the bucket is built.
\end{definition}

\textbf{Notation.} $n$ is the number of stored elements, $n_b = |B_b|$, $m_b$ the number of partitions of $B_b$, $P$ the target partition size of the bucket under consideration, $\alpha$ the slack factor, $G_b = \sum_{b'<b} n_{b'}$ the global index of the first element of $B_b$, and $\bar{w} = \frac{1}{n}\sum_{x \in \mathcal{S}} \mathrm{bw}(x)$ the average effective byte-width. Note that $\sum_b b\, n_b = n\bar{w}$.

\textbf{Cost model.} We count comparisons, element moves and digit extractions as unit-cost operations. Since an element has at most $b_{\max}=32$ bytes, each of them takes $\mathcal{O}(1)$ machine words; bounds in which $b_{\max}$ appears as an additive or multiplicative term make this dependence explicit.

\textbf{Problem statement.} Given an unsorted collection of $n$ unsigned integers with $\mathrm{bw}(x) \leq b_{\max}$, build a data structure that (i) stores each element in $\mathrm{bw}(x)$ bytes plus a constant fraction of slack, (ii) keeps the collection sorted, (iii) supports membership queries in $\mathcal{O}(\log n_b)$ time and indexed access, and (iv) supports insertions and deletions in time sublinear in $n_b$, using $\mathcal{O}(n\bar{w})$ bytes for the data plus $o(n)$ words of metadata.

\section{Proposing the SuccinctSortedArray Structure}\label{sec3}

The structure is organized around one decision: elements are grouped by effective byte-width before anything else is done. Inside a bucket every element has the same width $b$, so a partition is a plain array of $b$-byte records. This has three consequences. First, random access and binary search inside a partition need no decoding, unlike variable-length codes. Second, an insertion or deletion shifts $b$-byte records with a single \texttt{memmove}, so the bytes moved per update depend on the width of the value being inserted, not on the widest value in the collection. Third, sorting a bucket takes $b$ radix passes instead of $b_{\max}$, and by Proposition~\ref{prop:preordering} the sorted buckets need no merging. The price is that compression happens only at byte granularity and only between buckets: if all values have the same width, nothing is saved (Section~\ref{sec5}). Under skewed distributions, where most values are small, the saving is large. The rest of the design (partitions, slack and the position index) serves to make updates on these fixed-width arrays cheap.

\subsection{Construction}\label{sec3.1}

\begin{figure}[t]
\centering
\includegraphics[width=\textwidth]{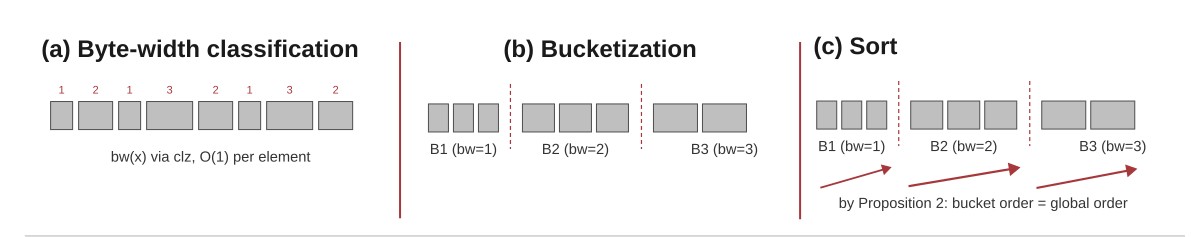}
\caption{(a)--(c) Construction pipeline: byte-width classification, bucketization, and
per-bucket sort.}
\label{fig:structure}
\end{figure}

Construction proceeds in three phases (Algorithm~\ref{algo:build}, Figure~\ref{fig:structure}). \textbf{Phase 1 (classification)} scans the input once: for each element $v$ it computes $b = \mathrm{bw}(v)$ and appends $v$ to bucket $B_b$. 

\textbf{Phase 2 (sorting)} sorts each non-empty bucket with a byte-wise LSD Radix Sort restricted to its $b$ significant bytes. Since all elements of $B_b$ have the same effective width, the sort makes exactly $b$ passes of Counting Sort on 8-bit digits, and the 256-entry count array is reused across buckets. Each sorted bucket is then divided into $\lceil n_b/P \rceil$ partitions whose sizes differ by at most one, with target size $P=\max(4,\lfloor\sqrt{n_b}\rfloor)$ and slack factor $\alpha$. The square root balances partition size against number of partitions (Section~\ref{sec3.6}); the lower bound 4 is required by the size invariant (the proof of Lemma~\ref{lem:splitting} uses $P-1\ge\tfrac34P$) and avoids degenerate partitions in small buckets. The slack factor $\alpha$ is the fraction of free slots reserved in each partition at construction and added whenever a full partition grows (Section~\ref{sec3.3}): a larger $\alpha$ makes reallocations rarer (amortized $\mathcal{O}(1/\alpha)$ per insertion) at the cost of more unused memory. We use $\alpha=0.01$.

\textbf{Phase 3 (position index)} computes the global offsets $G_b$ and builds, for each bucket, a Fenwick tree over the partition sizes (Section~\ref{sec3.2}); the jump tables are marked invalid and built lazily on demand.

\begin{algorithm}[h]
\caption{Construction of SuccinctSortedArray}
\label{algo:build}
\begin{algorithmic}[1]
\Require Unsorted array $A$ of $n$ unsigned integers; slack factor $\alpha$;
         target partition size $P$ (default $P = \max(4, \lfloor\sqrt{n_b}\rfloor)$ per bucket).
\Ensure Globally sorted, bucket-partitioned structure with consistent metadata.
\State Initialize $buckets[1 \dots b_{\max}]$ with empty lists
\Statex \Comment{\textbf{Phase 1: Classification --- $\mathcal{O}(n)$}}
\For{each $v \in A$}
  \State $b \gets \Call{bw}{v}$ \Comment{$\mathcal{O}(1)$ via \texttt{clz}}
  \State $buckets[b].\Call{append}{v}$
\EndFor
\Statex \Comment{\textbf{Phase 2: Sorting --- $\mathcal{O}(b \cdot n_b)$ per bucket}}
\For{$b \gets 1$ \textbf{to} $b_{\max}$}
  \If{$buckets[b]$ is non-empty}
    \State $\Call{RadixSort}{buckets[b],\; b}$ \Comment{LSD, $b$ passes of Counting Sort}
    \State $P \gets \max(4, \lfloor\sqrt{n_b}\rfloor)$ \Comment{default; configurable}
    \State $\Call{Partition}{buckets[b],\; P,\; \alpha}$
  \EndIf
\EndFor
\Statex \Comment{\textbf{Phase 3: Position index --- $\mathcal{O}(\sum_b m_b + b_{\max})$}}
\State $s \gets 0$
\For{$b \gets 1$ \textbf{to} $b_{\max}$}
  \State $G_b \gets s$; \quad $s \gets s + n_b$ \Comment{global offset of $B_b$}
  \State $F_b \gets \Call{BuildFenwick}{buckets[b]}$ \Comment{$\mathcal{O}(m_b)$}
  \State $\mathit{valid}_b \gets \textbf{false}$ \Comment{jump table built lazily}
\EndFor
\end{algorithmic}
\end{algorithm}

The sorting cost for bucket $B_b$ is $T(B_b) = \mathcal{O}(b \cdot n_b)$, giving:
\begin{equation}
T_{\text{total}} = \sum_{b=1}^{b_{\max}} \mathcal{O}(b \cdot n_b).
\label{eq:sort_cost}
\end{equation}
In the worst case (all elements in the widest bucket), this collapses to $\mathcal{O}(b_{\max} \cdot n) = \mathcal{O}(n)$. Under skewed distributions most elements land in small-$b$ buckets, making the effective sort work substantially less.

\begin{theorem}[Construction cost]
\label{thm:construction}
Let $b_{\max}$ be a constant ($b_{\max}=32$ in our implementation).
Given an unsorted array $A$ of $n$ unsigned integers of width at most 32 bytes, Algorithm~\ref{algo:build} builds a globally sorted, bucket-partitioned representation of $A$ in $\mathcal{O}(n\bar{w})$ time and $\mathcal{O}(\max_b n_b)$ auxiliary space in addition to the buckets. Since $\bar{w} \le b_{\max}$, this is $\mathcal{O}(n)$ time; a fixed-width LSD Radix Sort performs $n\,b_{\max}$ element passes.
\end{theorem}

\begin{proof}
Classification is a single pass with $\mathcal{O}(1)$ work per element. Sorting $B_b$ takes $b$ passes, each costing $\mathcal{O}(n_b + 2^8)$, for a total of $\mathcal{O}(b\,n_b + 2^8 b)$ time and $\mathcal{O}(n_b)$ auxiliary space that is reused across buckets. Summing over buckets, $\sum_{b=1}^{b_{\max}} \mathcal{O}(b\,n_b + 2^8 b) = \mathcal{O}(n\bar{w} + 2^8 b_{\max}^2) = \mathcal{O}(n\bar{w})$, where the second term is a constant. Partitioning copies each element once. Phase~3 visits each of the $\sum_b m_b \le n$ partitions and each bucket once, in $\mathcal{O}(n + b_{\max})$ time.
\end{proof}

\begin{proposition}[Pre-ordering by bucket]
\label{prop:preordering}
For all $x \in B_b$ and $y \in B_{b+1}$, $x < y$. Consequently, concatenating the individually sorted buckets yields a globally sorted sequence without additional merging.
\end{proposition}
\begin{proof}
$x \in B_b \Rightarrow 2^{8(b-1)} \leq x < 2^{8b}$; $y \in B_{b+1} \Rightarrow 2^{8b} \leq y$; hence $x < 2^{8b} \leq y$.
\end{proof}

\begin{remark}
Proposition~\ref{prop:preordering} relies on unsigned semantics and fails for two's-complement signed integers or IEEE~754 floats; the structure is therefore restricted to non-negative integers.
\end{remark}

\subsection{Search and Access}\label{sec3.2}

Positions are derived from per-bucket data. Each bucket keeps (i)~its global offset $G_b$ and its size $n_b$; (ii)~a Fenwick tree $F_b$ over the sequence $(\Pi_0.\texttt{count},\dots,\Pi_{m_b-1}.\texttt{count})$, which supports point
updates, prefix sums and \emph{descent} (locating the partition that contains a given local position) in $\mathcal{O}(\log m_b)$ time~\cite{fenwick1994}; and (iii)~a \emph{jump table}, described below together with the access operation. By Lemma~\ref{lem:size}, $m_b = \Theta(n_b/P)$, hence $\mathcal{O}(\log m_b) = \mathcal{O}(\log(n_b/P))$.

\textbf{Search.} A membership query for value $v$ proceeds in three steps, each with an early-exit condition (Algorithm~\ref{algo:search}).

\textit{Step 1 (bucket).} Compute $b = \mathrm{bw}(v)$. If $B_b$ is empty, return ``not found''; no element of another bucket can equal $v$.

\textit{Step 2 (partition).} Binary-search the \texttt{max\_val} fields of the $m_b$ partitions of $B_b$ for the leftmost partition $\Pi_i$ with $\texttt{max\_val}(\Pi_i) \geq v$. If the last partition has $\texttt{max\_val} < v$, return ``not found''. Cost: $\mathcal{O}(\log(n_b/P))$.

\textit{Step 3 (local search).} Binary-search $\Pi_i$, which holds fewer than $2P$ elements, in $\mathcal{O}(\log P)$ time. The global index is $G_b + \sigma_b(i) + \mathit{loc}$, where $\sigma_b(i) = \sum_{q<i} \Pi_q.\texttt{count}$ is read in $\mathcal{O}(1)$ time from the jump table if it is valid and otherwise computed as a Fenwick prefix sum in $\mathcal{O}(\log(n_b/P))$ time.

\begin{algorithm}[h]
\caption{Membership search (\texttt{bbsearch})}
\label{algo:search}
\begin{algorithmic}[1]
\Require Query value $v$.
\Ensure Global index of $v$ if present, $-1$ otherwise.
\State $b \gets \Call{bw}{v}$; \quad $parts \gets buckets[b]$
  \Comment{\textbf{Step 1:} $\mathcal{O}(1)$}
\If{$parts$ is empty} \Return $-1$ \EndIf
\If{$v > parts[\text{last}].\texttt{max\_val}$} \Return $-1$ \EndIf
\Statex \Comment{\textbf{Step 2:} binary search over $\texttt{max\_val}$ --- $\mathcal{O}(\log(n_b/P))$}
\State $i \gets \Call{BinSearchPartitions}{parts,\; v}$
  \Comment{first $\Pi_i$ with $\texttt{max\_val} \geq v$}
\State $\Pi \gets parts[i]$
\Statex \Comment{\textbf{Step 3:} local binary search --- $\mathcal{O}(\log P)$}
\State $L \gets 0$; \; $R \gets \Pi.\texttt{count}$; \; $\mathit{loc} \gets -1$
\While{$L < R$}
  \State $m \gets L + \lfloor(R-L)/2\rfloor$; \quad $u \gets \Pi.\Call{get}{m}$
  \If{$u < v$}
    \State $L \gets m+1$
  \ElsIf{$u > v$}
    \State $R \gets m$
  \Else
    \State $\mathit{loc} \gets m$
    \State \textbf{break}
  \EndIf
\EndWhile
\If{$\mathit{loc} = -1$} \Return $-1$ \EndIf
\If{$\mathit{valid}_b$}
  \State $\sigma \gets S_b[i]$ \Comment{$\mathcal{O}(1)$}
\Else
  \State $\sigma \gets \Call{FenwickPrefix}{F_b,\; i}$ \Comment{$\mathcal{O}(\log(n_b/P))$}
\EndIf
\State \Return $G_b + \sigma + \mathit{loc}$
\end{algorithmic}
\end{algorithm}

\begin{theorem}[Search complexity]
\label{thm:search}
Membership queries take $\mathcal{O}(\log n_b)$ time, independently of $P$, where $b = \mathrm{bw}(v)$.
\end{theorem}
\begin{proof}
Steps 1--3 cost $\mathcal{O}(1) + \mathcal{O}(\log(n_b/P)) + \mathcal{O}(\log P)$. Applying $\log(a)+\log(b)=\log(ab)$: $\mathcal{O}(\log(n_b/P) + \log P) = \mathcal{O}(\log n_b),$
and computing the global offset adds at most $\mathcal{O}(\log(n_b/P))$, so the total is $\mathcal{O}(\log n_b)$.
\end{proof}

\textbf{Access by index.} To retrieve the element at global index $i$, the structure finds the bucket $B_b$ with $G_b \le i < G_b + n_b$ by scanning at most $b_{\max}$ bucket ranges and computes the local position $j = i - G_b$. The partition that contains $j$ is obtained from a \emph{jump table} with a single memory access, and the element is read at its local offset.

\textit{Jump table.} For bucket $B_b$ let
\[
  K_b = 2^{\lfloor \log_2 \lfloor P/2 \rfloor \rfloor}
\]
(capped at $2^{\lfloor \log_2 n_b \rfloor}$ when $n_b < K_b$, which by Lemma~\ref{lem:size} can only happen when $m_b = 1$). In the uncapped case $\lfloor P/4 \rfloor < K_b \le \lfloor P/2 \rfloor$, so $K_b > P/4$, and division by $K_b$ is a bit shift. The jump table consists of two arrays:
\begin{itemize}
  \item $S_b[p] = \sum_{q<p} \Pi_q.\texttt{count}$ for $0 \le p < m_b$, the local position of the first element of $\Pi_p$;
  \item $J_b[t] = \max\{\, p : S_b[p] \le t K_b \,\}$ for $0 \le t \le \lfloor n_b / K_b \rfloor$, i.e., the partition containing local position $tK_b$ (the last partition when $tK_b \ge n_b$).
\end{itemize}
Both arrays are computed by Algorithm~\ref{algo:rebuildjump} in a single left-to-right pass. The table of $B_b$ is \emph{valid} when it reflects the current partition sizes; every insertion or deletion in $B_b$ merely marks it invalid in $\mathcal{O}(1)$ time (Section~\ref{sec3.3}).

\begin{algorithm}[h]
\caption{Jump-table reconstruction (\texttt{rebuild\_jump})}
\label{algo:rebuildjump}
\begin{algorithmic}[1]
\Require Bucket $B_b$ with partitions $\Pi_0,\dots,\Pi_{m_b-1}$.
\Ensure Valid jump table $(K_b, S_b, J_b)$.
\State $s \gets 0$
\For{$p \gets 0$ \textbf{to} $m_b - 1$} \Comment{prefix sums --- $\mathcal{O}(m_b)$}
  \State $S_b[p] \gets s$; \quad $s \gets s + \Pi_p.\texttt{count}$
\EndFor
\State $K_b \gets 2^{\lfloor \log_2 \min(\lfloor P/2 \rfloor,\, n_b) \rfloor}$
\State $p \gets 0$
\For{$t \gets 0$ \textbf{to} $\lfloor n_b / K_b \rfloor$} \Comment{$\mathcal{O}(n_b/K_b)$ entries}
  \While{$p + 1 < m_b$ \textbf{and} $S_b[p] + \Pi_p.\texttt{count} \le t K_b$}
    \State $p \gets p + 1$ \Comment{$p$ only moves forward}
  \EndWhile
  \State $J_b[t] \gets p$
\EndFor
\State $\mathit{valid}_b \gets \textbf{true}$; \quad $\mathit{reads}_b \gets 0$
\end{algorithmic}
\end{algorithm}

Algorithm~\ref{algo:access} shows the complete operation. If the jump table of $B_b$ is valid, the candidate partition is $p = J_b[\,j \gg \log_2 K_b\,]$, followed by a forward adjustment that, by Lemma~\ref{lem:jump}, takes at most one step. If the table is invalid, the partition is obtained by a Fenwick descent on $F_b$, which returns the largest $p$ with $\sum_{q<p} \Pi_q.\texttt{count} \le j$ together with the remainder $r = j - \sum_{q<p} \Pi_q.\texttt{count}$ in a single top-down pass of $\mathcal{O}(\log m_b)$ steps. A counter $\mathit{reads}_b$ records how many reads have used this slower path since the last modification of $B_b$; once it reaches a threshold $\theta_b = \Theta(m_b)$ (in our implementation $\theta_b = \max(m_b, 8)$), the table is rebuilt and subsequent reads use the fast path. The reconstruction is thus charged to reads of $B_b$ and never to updates.

\begin{algorithm}[h]
\caption{Access by index (\texttt{lookup})}
\label{algo:access}
\begin{algorithmic}[1]
\Require Global index $i$ with $0 \le i < n$.
\Ensure The element at global position $i$.
\State find $b$ with $G_b \le i < G_b + n_b$ \Comment{$\mathcal{O}(b_{\max})$}
\State $j \gets i - G_b$
\If{\textbf{not} $\mathit{valid}_b$}
  \State $\mathit{reads}_b \gets \mathit{reads}_b + 1$
  \If{$\mathit{reads}_b < \theta_b$}
    \State $(p, r) \gets \Call{FenwickDescend}{F_b,\; j}$ \Comment{$\mathcal{O}(\log(n_b/P))$}
    \State \Return $\Pi_p.\Call{get}{r}$
  \EndIf
  \State $\Call{RebuildJump}{b}$ \Comment{Alg.~\ref{algo:rebuildjump}, $\mathcal{O}(n_b/P)$}
\EndIf
\State $p \gets J_b[\, j \gg \log_2 K_b \,]$ \Comment{one memory access}
\While{$p + 1 < m_b$ \textbf{and} $S_b[p] + \Pi_p.\texttt{count} \le j$}
  \State $p \gets p + 1$ \Comment{at most once (Lemma~\ref{lem:jump})}
\EndWhile
\State \Return $\Pi_p.\Call{get}{j - S_b[p]}$
\end{algorithmic}
\end{algorithm}

\begin{lemma}[Bounded adjustment]
\label{lem:jump}
If the jump table of $B_b$ is valid, the adjustment loop of Algorithm~\ref{algo:access} executes at most one iteration.
\end{lemma}
\begin{proof}
If $m_b = 1$ the loop does not execute. Otherwise, let $t = \lfloor j/K_b \rfloor$ and $p = J_b[t]$, so that $tK_b \le j < (t+1)K_b$. By definition of $J_b$, $S_b[p] \le tK_b \le j$, and, if $p+1 < m_b$, maximality of $p$ gives $S_b[p+1] > tK_b$. If $j$ lies in $\Pi_p$ the loop does not execute. Otherwise $j \ge S_b[p] + \Pi_p.\texttt{count} = S_b[p+1]$, and by Lemma~\ref{lem:size} $\Pi_{p+1}.\texttt{count} \ge \lfloor P/2 \rfloor \ge K_b$, hence
\[
  S_b[p+1] + \Pi_{p+1}.\texttt{count} \;>\; tK_b + K_b \;>\; j .
\]
Therefore $j \in \Pi_{p+1}$ and the loop stops after one iteration.
\end{proof}

\begin{theorem}[Access by index]
\label{thm:access}
Let $B_b$ be the bucket containing global index $i$.
\begin{enumerate}
    \item[(a)] If the jump table of $B_b$ is valid, access takes $\mathcal{O}(b_{\max}) = \mathcal{O}(1)$ time in the worst case.
    \item[(b)] Otherwise, access takes $\mathcal{O}(b_{\max} + \log(n_b/P))$ time, plus a table reconstruction of cost $\mathcal{O}(n_b/P)$ that is triggered only after $\theta_b = \Theta(n_b/P)$ consecutive reads of $B_b$ without intervening modifications, contributing $\mathcal{O}(1)$ amortized per read.
\end{enumerate}
Consequently, any sequence of $r$ reads of $B_b$ between two modifications costs
\[
  \mathcal{O}\big(r + \min(r, \theta_b)\log(n_b/P)\big),
\]
i.e., $\mathcal{O}(1)$ amortized per read once $r = \Omega\big((n_b/P)\log(n_b/P)\big)$.
\end{theorem}

\begin{proof}
Bucket identification scans at most $b_{\max}$ ranges. (a)~The table lookup is a single array access, the adjustment loop runs at most once (Lemma~\ref{lem:jump}), and $\Pi_p.\Call{get}{\cdot}$ reads a fixed-width field in $\mathcal{O}(1)$ time. (b)~The Fenwick descent takes $\mathcal{O}(\log m_b) = \mathcal{O}(\log(n_b/P))$ time (Lemma~\ref{lem:size}). Algorithm~\ref{algo:rebuildjump} computes $S_b$ in $\mathcal{O}(m_b)$ time and fills $\lfloor n_b/K_b \rfloor + 1$ entries of $J_b$ while $p$ advances monotonically, in $\mathcal{O}(m_b + n_b/K_b)$ total. Since $K_b > P/4$ and $m_b = \Theta(n_b/P)$, this is $\mathcal{O}(n_b/P)$. It is executed only after $\theta_b = \Theta(m_b)$ slow reads, to which its cost is charged at $\mathcal{O}(1)$ each. Summing, the first $\min(r,\theta_b)$ reads cost $\mathcal{O}(\log(n_b/P))$ each, the reconstruction (if reached) is absorbed as above, and the remaining reads cost $\mathcal{O}(1)$ each by~(a).
\end{proof}

\subsection{Insertion and Deletion}\label{sec3.3}

\begin{figure}[t]
\centering
\includegraphics[width=\textwidth]{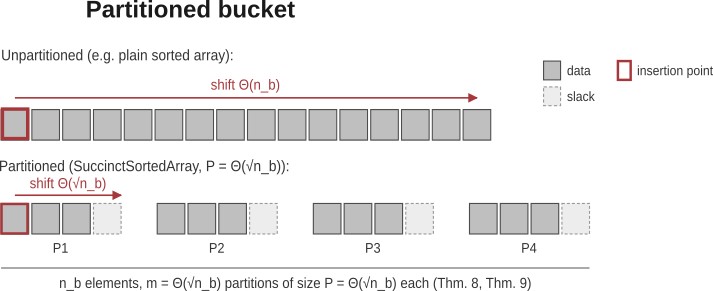}
\caption{Effect of partitioning on worst-case insertion shift cost.}
\label{fig:insertioncost}
\end{figure}

A bucket stored as a single array would shift up to $n_b$ elements per update. Partitions confine all data movement to the block that receives the modification, so an update shifts fewer than $2P$ elements (Figure~\ref{fig:insertioncost}).

\textbf{Insertion.} Algorithm~\ref{algo:insert} describes the procedure. After computing $b = \mathrm{bw}(v)$, a binary search over \texttt{max\_val} locates the target partition, and a local binary search finds the insertion point. The elements after it within the partition are shifted with a \texttt{memmove}. At construction each partition receives a fraction $\alpha$ of extra slots ($\alpha=0.01$ in our experiments); if the partition is full, its capacity is extended by $\max(1, \lfloor \alpha \cdot \texttt{capacity} \rfloor)$ slots before inserting. If the element count reaches $2P$, the partition is split (Section~\ref{sec3.4}).

\begin{algorithm}[h]
\caption{Dynamic insertion (\texttt{insert})}
\label{algo:insert}
\begin{algorithmic}[1]
\Require Value $v$; slack factor $\alpha$.
\Ensure $v$ inserted maintaining global sorted order and metadata consistency.
\State $b \gets \Call{bw}{v}$; \quad $parts \gets buckets[b]$
\Statex \Comment{\textbf{Step 1: Locate or create target partition}}
\If{$parts$ is empty}
  \State $\Pi \gets \Call{NewPartition}{\textit{init\_cap},\; b}$
  \State $parts.\Call{append}{\Pi}$; \quad $\mathit{idx} \gets 0$
\Else
  \State $\mathit{idx} \gets \Call{BinSearchPartitions}{parts,\; v}$
    \Comment{first $\Pi$ with $\texttt{max\_val} \geq v$}
  \If{$\mathit{idx}$ not valid} $\mathit{idx} \gets parts.\text{size}()-1$ \EndIf
\EndIf
\State $\Pi \gets parts[\mathit{idx}]$
\Statex \Comment{\textbf{Step 2: Manage capacity (slack)}}
\If{$\Pi.\Call{IsFull}{}$}
  \State $\textit{extra} \gets \max(1,\; \lfloor \Pi.\texttt{capacity} \cdot \alpha \rfloor)$
  \State $\Pi.\Call{Resize}{\Pi.\texttt{capacity} + \textit{extra}}$
    \Comment{amortized cost}
\EndIf
\Statex \Comment{\textbf{Step 3: Local insertion --- $\mathcal{O}(P)$ shift}}
\State $\ell \gets \Call{LocalBinSearch}{\Pi,\; v}$
\State $\Pi.\Call{ShiftAndInsert}{\ell,\; v}$
\Statex \Comment{\textbf{Step 4: Update metadata and position index}}
\State $\Pi.\texttt{max\_val} \gets \Pi.\Call{Last}{}$
\If{$\Pi.\texttt{count} = 2P$}
  \State $\Call{Split}{\Pi,\; parts,\; \mathit{idx}}$
    \Comment{two partitions of size $P$}
  \State $F_b \gets \Call{BuildFenwick}{parts}$
    \Comment{$\mathcal{O}(n_b/P)$; amortized by Lemma~\ref{lem:splitting}}
\ElsIf{$parts$ was empty}
  \State $F_b \gets \Call{BuildFenwick}{parts}$ \Comment{$\mathcal{O}(1)$}
\Else
  \State $\Call{FenwickAdd}{F_b,\; \mathit{idx},\; +1}$ \Comment{$\mathcal{O}(\log(n_b/P))$}
\EndIf
\State $n_b \gets n_b + 1$; \quad $G_{b'} \gets G_{b'} + 1$ \textbf{for all} $b' > b$
  \Comment{$\mathcal{O}(b_{\max})$}
\State $\mathit{valid}_b \gets \textbf{false}$; \quad $\mathit{reads}_b \gets 0$
  \Comment{jump table rebuilt lazily}
\end{algorithmic}
\end{algorithm}

Deletion by value locates the element with Steps 1--3 of
Algorithm~\ref{algo:search} (lines 1--16); deletion by global index locates it
with the Fenwick descent of Algorithm~\ref{algo:access} (lines 1--2 and 6).

\textbf{Deletion.} Deletion by value locates the element with Steps 1--3 of Algorithm~\ref{algo:search} (lines 1--16); deletion by global index locates it with the Fenwick descent of Algorithm~\ref{algo:access} (lines 1--2 and 6). The elements after it within the partition are shifted left and \texttt{max\_val} is refreshed. If the partition falls below $\lfloor P/2 \rfloor$ elements, an underflow repair restores the size invariant (Section~\ref{sec3.4}).

After every update, the Fenwick tree $F_b$ receives a point update in $\mathcal{O}(\log(n_b/P))$ time, $n_b$ and the offsets $G_{b'}$ of the following buckets $b' > b$ are adjusted in $\mathcal{O}(b_{\max})$ time, and the jump table of $B_b$ is invalidated in $\mathcal{O}(1)$ time by setting $\mathit{valid}_b \gets \textbf{false}$ and $\mathit{reads}_b \gets 0$. Splits and merges change the number of partitions, so they also shift the partition descriptors of $B_b$ and rebuild $F_b$, both in $\mathcal{O}(m_b) = \mathcal{O}(n_b/P)$ time.

\subsection{Dynamic Partition Maintenance}\label{sec3.4}

Two rules keep every partition between $\lfloor P/2 \rfloor$ and $2P-1$ elements.

\textbf{Split.} When an insertion brings a partition to $2P$ elements, it is split into two partitions of $P$ elements.

\textbf{Underflow repair.} When a deletion leaves a partition $\Pi_p$ of a bucket with $m_b \ge 2$ partitions with fewer than $\lfloor P/2 \rfloor$ elements, it is combined with its smaller neighbor $\Pi_q$. Let $c = \Pi_p.\texttt{count} + \Pi_q.\texttt{count}$. If $c \le \tfrac{3}{2}P$, the two partitions are \emph{merged} into one and $F_b$ is rebuilt, in $\mathcal{O}(P + n_b/P)$ time. Otherwise the pair is \emph{redistributed}, as in B-trees~\cite{Cormen2009}: boundary elements move between the two contiguous blocks until the left partition holds $\lfloor c/2 \rfloor$ elements and the right one $\lceil c/2 \rceil$, at a cost of $\mathcal{O}(P)$ moves and two Fenwick point updates. In both cases \texttt{max\_val} is updated for the affected partitions. A partition that becomes empty (possible only when $m_b = 1$) is removed.

\begin{lemma}[Size invariant]
\label{lem:size}
Let $P \ge 4$. After construction and after every insertion and deletion, every partition of a bucket with $m_b \ge 2$ partitions holds between $\lfloor P/2 \rfloor$ and $2P-1$ elements. Consequently $n_b/(2P) \le m_b \le n_b/\lfloor P/2 \rfloor$, i.e., $m_b = \Theta(n_b/P)$, for every multi-partition bucket at all times. If, moreover, the bucket was built with $n_b \ge P(P-1)$, then right after construction every partition holds at least $P-1$ elements.
\end{lemma}
\begin{proof}
By induction on the operations. After construction, a bucket is divided into $k = \lceil n_b/P \rceil$ partitions whose sizes differ by at most one and do not exceed $P$. If $k \ge 2$, then $n_b > P$ and $k \le n_b/P + 1 < 2n_b/P$, so every partition holds at least $\lfloor n_b/k \rfloor \ge \lfloor P/2 \rfloor$ elements. If $n_b \ge P(P-1)$, then $n_b/k \ge Pn_b/(n_b+P) \ge P-1$. \emph{Insertion} increases one count by one; if it reaches $2P$ the partition is split into two of size $P$, so both bounds hold. \emph{Deletion} decreases one count by one; if it drops below $\lfloor P/2 \rfloor$, the underflow repair runs. A merge produces a partition with $c \le \tfrac{3}{2}P < 2P$ elements and $c \ge \Pi_q.\texttt{count} \ge \lfloor P/2 \rfloor$ by the induction hypothesis on the neighbor. A redistribution is applied only when $c > \tfrac{3}{2}P$, so both resulting partitions hold at least $\lfloor c/2 \rfloor \ge \tfrac{3}{4}P - \tfrac12 \ge \lfloor P/2 \rfloor$ elements; and since $c < \lfloor P/2 \rfloor + 2P$, each holds at most $\lceil c/2 \rceil < \tfrac{5}{4}P + 1 \le 2P - 1$. The bounds on $m_b$ follow from $n_b = \sum_p \Pi_p.\texttt{count}$.
\end{proof}

\begin{lemma}[Amortized restructuring cost]
\label{lem:splitting}
Over any sequence of $m_I$ insertions and $m_D$ deletions, at most $2m_I/P$ splits and at most $4(m_D + \Phi_0)/P$ underflow repairs are performed, where $\Phi_0 = 0$ if every bucket was built with $n_b \ge P(P-1)$ and $\Phi_0 = \mathcal{O}(b_{\max})$ with the default $P = \max(4, \lfloor\sqrt{n_b}\rfloor)$. Each restructuring costs $\mathcal{O}(P + n_b/P)$, so the amortized restructuring cost is $\mathcal{O}(1 + n_b/P^2)$ per update.
\end{lemma}

\begin{proof}
\emph{Cost per restructuring.} A split or merge copies $\mathcal{O}(P)$ elements, shifts the $\mathcal{O}(m_b)$ partition descriptors and rebuilds $F_b$ in $\mathcal{O}(m_b)$ time; a redistribution moves $\mathcal{O}(P)$ elements and performs two Fenwick point updates. By Lemma~\ref{lem:size}, $m_b = \mathcal{O}(n_b/P)$.

\emph{Splits.} Call a partition \emph{reset} when it is created (by construction, split or merge) or when its size is set by a redistribution. At a reset its size is at most $\tfrac{3}{2}P$: at most $P$ after construction or a split, at most $\tfrac32 P$ after a merge, and less than $\tfrac54 P + 1 \le \tfrac32 P$ after a redistribution. A split requires the size to reach $2P$, hence at least $P/2$ insertions into that partition since its last reset; we charge the split to these insertions. Each insertion targets a single partition and a split creates two new ones, so every insertion is charged at most once, and there are at most $2m_I/P$ splits.

\emph{Underflow repairs.} Let $\tau = \tfrac34 P$ and
\[
  \Phi = \sum_{b\,:\,m_b \ge 2}\;\; \sum_{p} \max\!\big(0,\; \tau - \Pi_p.\texttt{count}\big) \;\ge\; 0 .
\]
A bucket built with $n_b \ge P(P-1)$ has all its partitions of size at least $P - 1 \ge \tau$ (Lemma~\ref{lem:size}, $P \ge 4$) and contributes nothing to the initial value $\Phi_0$; with the default $P$, this fails only for buckets with fewer than 12 elements, each contributing $\mathcal{O}(1)$. A bucket created by an insertion starts with a single partition and does not contribute to $\Phi$. Insertions never increase $\Phi$, and neither do splits, which create two partitions of size $P \ge \tau$. A deletion increases $\Phi$ by at most one. A repair is triggered by a partition with at most $\lfloor P/2 \rfloor - 1$ elements, which contributes at least $\tau - P/2 + 1 = P/4 + 1$ to $\Phi$. \emph{Merge:} the merged partition contributes $\max(0, \tau - c)$; if $c \ge \tau$ the decrease is at least $P/4 + 1$, and otherwise both original partitions were below $\tau$ and the decrease is exactly $\tau > P/4$ (if the bucket is left with a single partition, its whole contribution leaves $\Phi$). \emph{Redistribution:} it is applied only when $c \ge \lfloor 3P/2 \rfloor + 1 \ge 3P/2 + 1/2$, so both resulting partitions hold at least $(c-1)/2 \ge 3P/4 - 1/4$ elements and contribute at most $1/4$ each; the decrease is at least $P/4 + 1/2$. Hence each repair decreases $\Phi$ by more than $P/4$, and at most $4(m_D + \Phi_0)/P$ repairs occur.

Multiplying the number of restructurings by their cost gives $\mathcal{O}\big((m_I + m_D + \Phi_0)(1 + n_b/P^2)\big)$ in total.
\end{proof}

\begin{remark}[Scope of the parameter $P$]
\label{rem:rebuild}
$P$ is fixed when a bucket is built: $P=\max(4,\lfloor\sqrt{n_b}\rfloor)$ for buckets built from the input and a constant, 256 by default and configurable, for a bucket created by an insertion. Lemmas~\ref{lem:size} and~\ref{lem:splitting} hold for any fixed $P \ge 4$, so $m_b=\Theta(n_b/P)$ at all times, but the bounds that assume $P=\Theta(\sqrt{n_b})$ hold only while $n_b$ stays within a constant factor of the value used to choose $P$. With a constant $P$ the number of partitions is linear in $n_b$, with a small constant (about 3\% overhead for $P=256$ in Section~\ref{sec4.2}). An explicit operation, invoked by the user, rebuilds a bucket with a new $P$ in $\mathcal{O}(n_b)$ time without sorting. Invoking it whenever $n_b$ doubles or halves would keep $P=\Theta(\sqrt{n_b})$ at $\mathcal{O}(1)$ amortized cost per update~\cite{Overmars1983}; our implementation does not do this automatically.
\end{remark}

\begin{theorem}[Insertion / deletion complexity]
\label{thm:insertion}
An insertion, a deletion by value, or a deletion by index costs $\mathcal{O}(\log n_b + P + b_{\max})$ in the worst case when it does not trigger a restructuring, and $\mathcal{O}(P + n_b/P)$ additionally when it does. The amortized cost is $\mathcal{O}(\log n_b + P + b_{\max} + n_b/P^2)$. If, moreover, $b_{\max}=\mathcal{O}(P)$, $P=\Omega(\log n_b)$ and $P=\Omega(n_b^{1/3})$,
in particular for $P=\Theta(\sqrt{n_b})$ and constant $b_{\max}$, the amortized cost is $\mathcal{O}(P)$.
\end{theorem}

\begin{proof}
Locating the target costs $\mathcal{O}(\log n_b)$ (Theorem~\ref{thm:search}) or $\mathcal{O}(\log(n_b/P))$ by Fenwick descent, and the local shift moves fewer than $2P$ elements. Updating the position index costs $\mathcal{O}(\log(n_b/P) + b_{\max})$, where the $b_{\max}$ term comes from adjusting the offsets $G_{b'}$ of the following buckets. Growing the capacity of a partition copies $\mathcal{O}(P)$ elements and happens at most once every $\Omega(\alpha P)$ insertions into that partition, so it costs $\mathcal{O}(P)$ in the worst case and $\mathcal{O}(1/\alpha)$ amortized. Restructuring costs $\mathcal{O}(P + n_b/P)$ per occurrence and $\mathcal{O}(1 + n_b/P^2)$ amortized (Lemma~\ref{lem:splitting}). Under $P=\Omega(\log n_b)$ we have $\log n_b=\mathcal{O}(P)$; under $P=\Omega(n_b^{1/3})$ we have $n_b/P^2=\mathcal{O}(P)$; and under $b_{\max}=\mathcal{O}(P)$ the term $b_{\max}$ is also $\mathcal{O}(P)$. Hence all terms are $\mathcal{O}(P)$.
\end{proof}

\subsection{Space Complexity}\label{sec3.5}

The data component stores each element in $\mathrm{bw}(x)$ bytes, $n\bar{w}$ bytes in total. The overhead has three sources: (1)~slack, at most a constant factor $\mathcal{O}(1+\alpha)$ of the data volume; (2)~the fields of each partition; and (3)~the position index of Section~\ref{sec3.2}, which adds one Fenwick node and one entry of $S_b$ per partition and $\lfloor n_b/K_b \rfloor + 1$ entries of $J_b$ per bucket. Since $K_b > P/4$ and $n_b \le 2P m_b$ (Lemma~\ref{lem:size}), $J_b$ has at most $8m_b + 1$ entries. Items (2) and (3) therefore amount to a constant number $\mu$ of bytes per partition, plus $\mathcal{O}(1)$ words per bucket ($G_b$, $n_b$, $K_b$, $\mathit{valid}_b$, $\mathit{reads}_b$). With $P = \Theta(\sqrt{n_b})$ there are $\mathcal{O}(\sum_b \sqrt{n_b}) = \mathcal{O}(\sqrt{b_{\max} n})$ partitions, so the metadata is sublinear in $n$. In our implementation $S_b$ and $J_b$ use 32-bit entries, which suffices for buckets of fewer than $2^{32}$ elements; for $n = 2^{23}$ elements, the jump table occupied between 0.07\% and 0.53\% of the total space in the distributions of Section~\ref{sec4}.

\begin{lemma}[Capacity bound]
\label{lem:capacity}
Every partition of a bucket with target size $P$ has capacity at most $(1+\alpha)\,2P+1$ slots.
\end{lemma}
\begin{proof}
A partition is allocated at construction or by a split with at most $P$ elements and capacity at most $(1+\alpha)P+1$. A partition grows only when it is full, and then it holds at most $2P-1$ elements (at $2P$ it is split), so its new capacity is at most $2P-1+\max(1,\lfloor\alpha(2P-1)\rfloor)\le(1+\alpha)\,2P$. Merges and redistributions produce partitions of fewer than $2P$ elements and allocate capacity under the same rule.
\end{proof}

\begin{theorem}[Space]
\label{thm:space}
Let $M=\sum_b m_b$ be the total number of partitions. The structure occupies $\mathcal{O}\big(n\bar{w}+M+b_{\max}\big)$ bytes (with constants depending on $\alpha$), and $M=\Theta\big(\sum_b n_b/P_b\big)$, where $P_b$ is the target size of $B_b$. In particular, if $P_b=\Theta(\sqrt{n_b})$ then $M=\mathcal{O}(\sqrt{b_{\max}n})$, so the metadata is $o(n)$.
\end{theorem}
\begin{proof}
By Lemmas~\ref{lem:size} and~\ref{lem:capacity}, every partition of a multi-partition bucket holds at least $\lfloor P/2\rfloor$ elements and has capacity at most $(1+\alpha)2P+1$, so its data space is $\mathcal{O}(1+\alpha)$ times the bytes of its elements. Summing gives $\mathcal{O}(n\bar{w})$ bytes. Each partition also stores its fields (\texttt{count}, \texttt{capacity}, \texttt{width}, \texttt{max\_val} of at most $b_{\max}$ bytes) and its share of the position index (one Fenwick node, one $S_b$ entry and at most 8 entries of $J_b$), a constant $\mu$ of bytes, and each of the at most $b_{\max}$ buckets stores $\mathcal{O}(1)$ bytes ($G_b$, $n_b$, $K_b$, $\mathit{valid}_b$, $\mathit{reads}_b$). The bound on $M$ follows from Lemma~\ref{lem:size}. For $P_b=\Theta(\sqrt{n_b})$, Cauchy--Schwarz gives $M=\mathcal{O}(\sum_b\sqrt{n_b})\le\mathcal{O}(\sqrt{b_{\max}\sum_b n_b})$.
\end{proof}

\subsection{Choice of Partition Size}\label{sec3.6}

The parameter $P$ trades shifting cost against the number of partitions. By Theorem~\ref{thm:insertion}, an update costs
\[
  W(P) = \mathcal{O}(\log n_b + P + n_b/P)
\]
in the worst case, because a split or merge rebuilds the Fenwick tree and shifts $\mathcal{O}(m_b)$ descriptors, and
\[
  A(P) = \mathcal{O}(\log n_b + P + n_b/P^2)
\]
amortized. The metadata occupies $\Theta(n_b/P)$ words (Theorem~\ref{thm:space}).

\begin{theorem}[Choice of $P$]
\label{thm:optimal_p}
\begin{enumerate}
  \item[(a)] $W(P)$ is minimized, up to constant factors, by $P=\Theta(\sqrt{n_b})$, which gives $W = \Theta(\sqrt{n_b})$ and $\Theta(\sqrt{n_b})$ words of metadata.
  \item[(b)] $A(P)$ is minimized, up to constant factors, by $P = \Theta(n_b^{1/3})$, which gives $A = \Theta(n_b^{1/3})$, a worst-case cost of $\Theta(n_b^{2/3})$ and $\Theta(n_b^{2/3})$ words of metadata.
\end{enumerate}
\end{theorem}
\begin{proof}
(a) If $P \le \sqrt{n_b}$ then $n_b/P \ge \sqrt{n_b}$, and otherwise $P > \sqrt{n_b}$; hence $P + n_b/P \ge \sqrt{n_b}$ for every $P$, with equality up to a factor 2 at $P = \sqrt{n_b}$.
(b) If $P \le n_b^{1/3}$ then $n_b/P^2 \ge n_b^{1/3}$, and otherwise $P > n_b^{1/3}$; hence $P + n_b/P^2 \ge n_b^{1/3}$, attained up to a factor 2 at $P = n_b^{1/3}$. In both cases the $\log n_b$ term is of lower order.
\end{proof}

These are minimizers of the upper bounds of Theorem~\ref{thm:insertion}, not lower bounds for the problem. With $P = \Theta(\sqrt{n_b})$, both the worst-case and the amortized update cost are $\Theta(\sqrt{n_b})$; this is the configuration used in Section~\ref{sec4}, since it bounds the latency of every individual update. When throughput over long sequences matters more than the latency of single operations, $P = \Theta(n_b^{1/3})$ is asymptotically better.

\subsection{Summary of Theoretical Results}\label{sec3.7}

Table~\ref{tab:main_results} summarizes the main theoretical contributions and performance bounds of the proposed SuccinctSortedArray.

\begin{table}[ht]
\centering
\caption{Summary of theoretical results for SuccinctSortedArray.}
\label{tab:main_results}
\small
\begin{tabular}{lll}
\toprule
\textbf{Result} & \textbf{Operation / Property} & \textbf{Bound} \\
\midrule
Theorem~\ref{thm:construction} & Construction + sort & $\mathcal{O}(n\bar{w})$ time, $\mathcal{O}(\max_b n_b)$ aux.\ space \\
Theorem~\ref{thm:search} & Search & $\mathcal{O}(\log n_b)$, independent of $P$ \\
Theorem~\ref{thm:access} & Indexed access & $\mathcal{O}(1)$ (valid table); $\mathcal{O}(\log(n_b/P))$ otherwise \\
Lemma~\ref{lem:jump} & Jump-table adjustment & at most one step \\
Lemma~\ref{lem:size} & Size invariant & $\lfloor P/2\rfloor \le |\Pi| < 2P$, \; $m_b = \Theta(n_b/P)$ \\
Lemma~\ref{lem:splitting} & Split / merge / redistribution & $\mathcal{O}(1 + n_b/P^2)$ amortized per update \\
Theorem~\ref{thm:insertion} & Insertion / deletion & $\mathcal{O}(\log n_b + P + n_b/P^2)$ amortized \\
Theorem~\ref{thm:space} & Space overhead & $\mathcal{O}((1+\alpha) n \bar{w} + \mu M + \mu_0 b_{\max})$ bytes \\
Theorem~\ref{thm:optimal_p} & Choice of $P$ & $\Theta(\sqrt{n_b})$ worst case; $\Theta(n_b^{1/3})$ amortized \\
\bottomrule
\end{tabular}
\end{table}

\section{Experimental Evaluation}\label{sec4}
\subsection{Experimental Setup}\label{sec4.1}

\textbf{Hardware.} All experiments, except the energy measurements of Section~\ref{sec4.6}, ran on machine \textbf{LOGEN} at the Instituto de
Inform\'atica: AMD Ryzen Threadripper PRO 5975WX (32 cores, 64 threads), 128\,GB DDR4 at
3200\,MHz, 2\,TB SSD.

\textbf{Software.} Arch Linux (kernel \texttt{6.2.10-arch1-1}), GCC 16.1.1, C++23
(\texttt{-std=c++23 -O3 -march=znver3}). All implementations are single-threaded.

\textbf{Parameters.} The slack factor of SuccinctSortedArray (SSA) is $\alpha=0.01$ in all experiments. Unless stated otherwise, the target partition size is $P=\lfloor\sqrt{n_b}\rfloor$.

\textbf{Baselines.} \texttt{std::vector} (sorted, insertion via binary search +
\texttt{memmove}); \texttt{std::multiset} (Red-Black tree); \texttt{sdsl::dac\_vector} and
\texttt{sdsl::vlc\_vector} from SDSL-lite~\cite{Gog2014} (up to 64-bit values only);
\texttt{std::sort}, \texttt{pdqsort}~\cite{Peters2021}, \texttt{spreadsort}~\cite{Ross2002},
\texttt{ips4o}~\cite{Axtmann2017} (sequential). 

\textbf{Distributions.} Values of $W$ bytes are generated by first drawing the number of active bytes $b$ and then filling those $b$ bytes uniformly at random (the remaining bytes are zero).
\begin{itemize}
  \item \textbf{Full-uniform}: $b=W$. Almost every element needs the maximum width. Least favorable for compression.
  \item \textbf{Right-skewed}: $b=W-(\lfloor X\rfloor-1)$ truncated to $[1,W]$, with $X$ Pareto-distributed (shape $1.5$, minimum $1$). About 65\% of the values have width $W$, 15\% have $W-1$, and so on; the average width is about $W-0.93$ bytes.
  \item \textbf{Byte-uniform}: $b$ uniform in $[1,W]$, so all widths are equally frequent.
  \item \textbf{Pareto}: $b=\lfloor X\rfloor$ truncated to $[1,W]$, with $X$ Pareto-distributed (shape $1.5$, minimum $1$), i.e., $\Pr[b\ge k]=k^{-1.5}$. About 65\% of the values need one byte and the average width is 1.9 bytes at $W=8$. Most favorable for compression.
\end{itemize}

Value widths are $W=8$ (\texttt{uint64\_t}), 16 (\texttt{UInt128}), 24 (\texttt{UInt192}) and 32 bytes (\texttt{UInt256}); the last two are custom fixed size byte arrays. All random number generators are seeded with a fixed value (42).

\textbf{Protocols.}
\begin{itemize}
  \item \textbf{Partition selection (Section~\ref{sec4.2})}: uniformly distributed inputs with $n \in \{10^5,10^6,10^7\}$. We use one warm-up run and 7 repetitions per configuration, with 10,000 queries per run.
  \item \textbf{Memory (Section~\ref{sec4.3})}: 8 and 32 bytes, $n$ up to $2^{25}$. The size of SSA and of the SDSL structures is the one reported by \texttt{size\_in\_bytes}, which counts all the structure (SSA: data, slack, partition descriptors, Fenwick trees, jump tables and bucket headers); ``SSA (items)'' counts only the bytes of the elements. The vector is $nW$ bytes. Values are percentages of the vector. DACs and VLC are only compared at 8 bytes, since SDSL does not support wider keys.
  \item \textbf{Sorting (Section~\ref{sec4.4})}: 8--32 bytes, $n=2^{32}$ for 8 byte values and $2^{27}$ for wider ones. Wall-clock time of construction plus sorting from the same unsorted array; we report the best of 8 repetitions.
  \item \textbf{Dynamic operations (Section~\ref{sec4.5})}: 8-byte values, $n$ from $2^{10}$ to $2^{23}$; the protocol is detailed in that section.
  \item \textbf{Energy (Section~\ref{sec4.6})}: sorting at $n=2^{27}$, 8 and 32 bytes. The protocol follows the sorting experiment (Section~\ref{sec4.4}), with energy consumption measured during construction and sorting.
\end{itemize}

\subsection{Effect of Partition Size}\label{sec4.2}

We compare five choices of the target partition size $P$ on a single bucket of $n$
homogeneous 8-byte elements, which is the worst case for the partition index: constant
$P=256$, $P=\lfloor\log_2 n_b\rfloor$, $P=\lfloor\sqrt{n_b}\rfloor$,
$P=\lfloor n_b^{1/3}\rfloor$ and $P=\lfloor n_b/\log_{10} n_b\rfloor$. The two middle
choices minimize the worst-case and amortized update bounds of
Theorem~\ref{thm:optimal_p}; the last one has only $\mathcal{O}(\log n_b)$ partitions and
is included as the extreme that minimizes metadata. Table~\ref{tab:k_resumen} reports
$n=10^5$ and $n=10^7$. Overhead is the memory above the $8n$ bytes of raw data, counting
partition descriptors and the position index only; slack is excluded, since all
configurations use the same $\alpha=0.01$ and it adds the same fraction of the data for every
$P$. Search, insertion and deletion are in ns per operation.

\begin{table}[h]
\centering
\small
\caption{$P$ configuration comparison (single bucket, homogeneous 8-byte values). Overhead
  excludes slack. Bold: best per column and size. Times in ns per operation}
\label{tab:k_resumen}
\begin{tabular}{lcccc}
\toprule
\textbf{Configuration} & \textbf{Overhead} &
  \textbf{Search (ns)} & \textbf{Insert (ns)} & \textbf{Delete (ns)} \\
\midrule
\multicolumn{5}{l}{\textit{$n = 10^5$}} \\
\midrule
const $P=256$       & 3.78\%          & \textbf{209} & \textbf{440} & 355 \\
$P=\log_2 n_b$      & 50.55\%         & 226          & 746          & 1\,320 \\
$P=\sqrt{n_b}$      & 3.26\%          & 211          & 446          & 357 \\
$P=n_b^{1/3}$       & 17.95\%         & 215          & 510          & \textbf{335} \\
$P=n_b/\log_{10}n_b$ & \textbf{0.59}\% & 239         & 3\,794       & 2\,041 \\
\midrule
\multicolumn{5}{l}{\textit{$n = 10^7$}} \\
\midrule
const $P=256$       & 3.13\%          & 347          & 599          & 536 \\
$P=\log_2 n_b$      & 34.79\%         & 388          & \textbf{500} & \textbf{475} \\
$P=\sqrt{n_b}$      & 0.27\%          & 388          & 2\,259       & 2\,058 \\
$P=n_b^{1/3}$       & 3.73\%          & \textbf{345} & 535          & 516 \\
$P=n_b/\log_{10}n_b$ & \textbf{0.006}\% & 425        & 625\,073     & 562\,782 \\
\bottomrule
\end{tabular}
\end{table}

Search is largely insensitive to $P$, as predicted by Theorem~\ref{thm:search}. Memory overhead follows the number of partitions $\Theta(n_b/P)$: $P=\log_2 n_b$ is the worst (35--51\%), $P=n_b^{1/3}$ keeps 3.7--18\%, and $P=\sqrt{n_b}$ drops to 0.27\% at $n=10^7$. With $P=n_b/\log_{10}n_b$ there are only a handful of partitions, so the overhead is practically null (0.006\% at $n=10^7$), as expected, and it is the lowest-memory configuration.

That saving has a cost in updates. With $P=n_b/\log_{10}n_b$ each update shifts $\Theta(n_b/\log n_b)$ elements, and at $n=10^7$ insertion takes 625\,$\mu$s, about $280\times$ more than with $P=\sqrt{n_b}$. By contrast, $P=\sqrt{n_b}$ already reduces the overhead to 0.27\% of the data, while updates stay sublinear (2.3\,$\mu$s at $n=10^7$). Smaller $P$ is faster in updates ($P=256$, $P=n_b^{1/3}$ and $P=\log_2 n_b$ take 0.5--0.6\,$\mu$s at $n=10^7$), but pays 3.1--35\% of overhead.

We therefore use $P=\sqrt{n_b}$ in the remaining experiments: it has the lowest overhead among the configurations that keep updates in the microsecond range (0.27\% of the data at $n=10^7$, 2.3\,$\mu$s per insertion, more than two orders of magnitude below the sorted vector), which matches the goal of using as little additional space as possible while still supporting dynamic updates.

\subsection{Memory Usage}\label{sec4.3}

\begin{figure}[htbp]
\centering
\includegraphics[width=\textwidth]{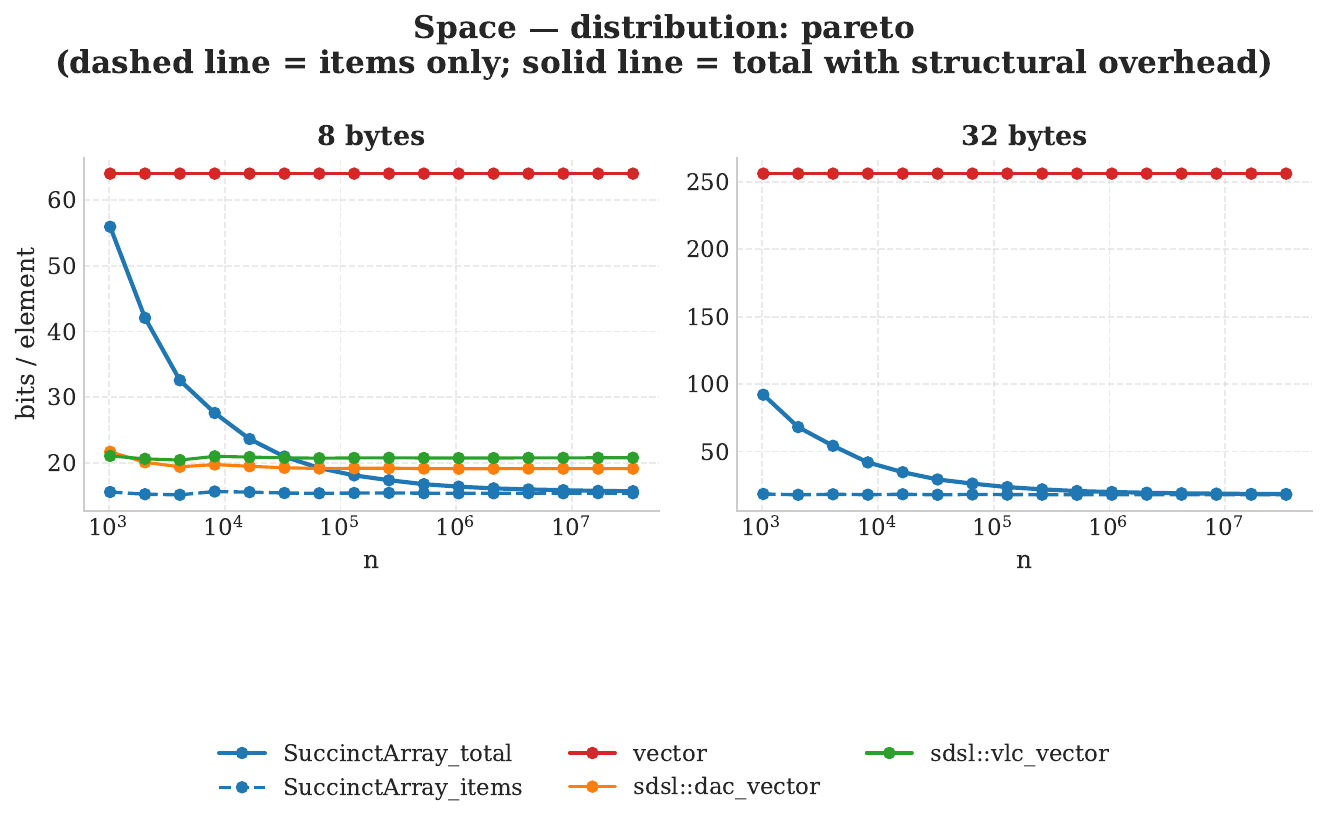}
\caption{Memory consumption vs.\ $n$, Pareto distribution, 8 and 32 bytes.}
\label{fig:memory_pareto}
\end{figure}

\begin{figure}[htbp]
\centering
\includegraphics[width=\textwidth]{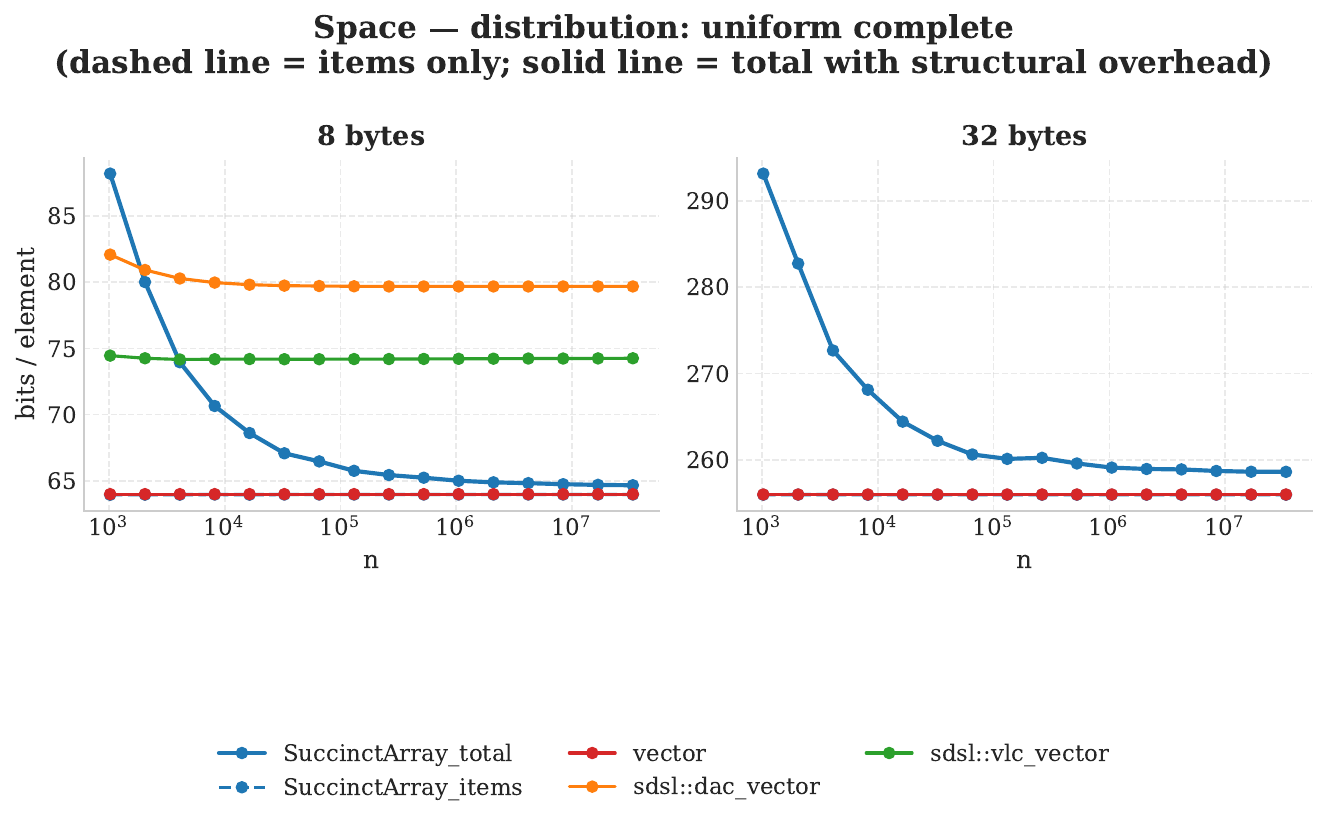}
\caption{Memory consumption vs.\ $n$, full-uniform distribution, 8 and 32 bytes.}
\label{fig:memory_uniform}
\end{figure}

Figures~\ref{fig:memory_pareto} and~\ref{fig:memory_uniform} show memory consumption as
$n$ grows, for the Pareto and full-uniform distributions respectively, at 8 and 32 bytes.

Table~\ref{tab:porcentaje_vector_n} reports memory consumption as a percentage of
\texttt{std::vector} for 8-byte values. ``SSA (total)'' includes data plus metadata; ``SSA
(items)'' shows compressed data alone (the lower bound for this structure).

\begin{table}[ht]
\centering
\small
\caption{Memory usage (\%) relative to \texttt{std::vector}, 8-byte values.
  Bold: best (smallest) total per row; \textit{italics}: compressed-data lower bound.}
\label{tab:porcentaje_vector_n}
\begin{tabular}{llrrrrr}
\toprule
Distribution & $n$ & SSA (total) & \textit{SSA (items)} & DACs & VLC & vector \\
\midrule
\multirow{5}{*}{full-uniform}
  & $2^{10}$ & 137.78 & \textit{99.92} & 128.23 & 116.33 & \textbf{100.00} \\
  & $2^{14}$ & 107.20 & \textit{99.94} & 124.69 & 115.92 & \textbf{100.00} \\
  & $2^{18}$ & 102.25 & \textit{99.95} & 124.48 & 115.92 & \textbf{100.00} \\
  & $2^{22}$ & 101.30 & \textit{99.95} & 124.48 & 115.98 & \textbf{100.00} \\
  & $2^{25}$ & 101.05 & \textit{99.95} & 124.48 & 116.02 & \textbf{100.00} \\
\midrule
\multirow{5}{*}{right-skewed}
  & $2^{10}$ & 153.66 & \textit{88.12} & 113.69 & 103.33 & \textbf{100.00} \\
  & $2^{14}$ & 101.86 & \textit{88.62} & 110.89 & 103.52 & \textbf{100.00} \\
  & $2^{18}$ & \textbf{91.98}  & \textit{88.36} & 110.38 & 103.31 & 100.00 \\
  & $2^{22}$ & \textbf{89.92}  & \textit{88.38} & 110.38 & 103.39 & 100.00 \\
  & $2^{25}$ & \textbf{89.48}  & \textit{88.36} & 110.36 & 103.41 & 100.00 \\
\midrule
\multirow{5}{*}{byte-uniform}
  & $2^{10}$ & 132.16 & \textit{55.39} & 73.25  & \textbf{68.28} & 100.00 \\
  & $2^{14}$ &  72.34 & \textit{56.41} & 70.91  & \textbf{68.78} & 100.00 \\
  & $2^{18}$ & \textbf{60.05}  & \textit{56.23} & 70.53  & 68.69 & 100.00 \\
  & $2^{22}$ & \textbf{57.61}  & \textit{56.20} & 70.47  & 68.69 & 100.00 \\
  & $2^{25}$ & \textbf{57.06}  & \textit{56.22} & 70.48  & 68.73 & 100.00 \\
\midrule
\multirow{5}{*}{Pareto}
  & $2^{10}$ & 87.38  & \textit{24.36} & 33.91  & \textbf{32.92} & 100.00 \\
  & $2^{14}$ & 36.94  & \textit{24.33} & \textbf{30.47} & 32.66 & 100.00 \\
  & $2^{18}$ & \textbf{27.16}  & \textit{24.14} & 30.02  & 32.48 & 100.00 \\
  & $2^{22}$ & \textbf{24.97}  & \textit{24.08} & 29.92  & 32.47 & 100.00 \\
  & $2^{25}$ & \textbf{24.53}  & \textit{24.06} & 29.91  & 32.50 & 100.00 \\
\bottomrule
\end{tabular}
\end{table}

Three trends emerge. First, for small $n$ ($2^{10}$) the metadata exceeds the compression savings in all distributions. Second, in the three distributions with compressible data (right-skewed, byte uniform and Pareto), SSA uses less memory than both DACs and VLC from $n=2^{18}$ at the latest. Full-uniform is incompressible by construction, since almost every value uses all $W$ bytes; there SSA stays within 2.3\% of the plain vector from $n=2^{18}$ (1.05\% above it at $2^{25}$), whereas DACs and VLC add 24\% and 16\%. Third, under Pareto SSA stabilizes near 16 bits per element, against about 19 for DACs and 21 for VLC, i.e., 18--25\% less than the static baselines and 75\% less than the vector. For 32-byte values under Pareto the reduction with respect to the vector reaches about 93\% (Figure~\ref{fig:memory_pareto}). Finally, \texttt{std::multiset} is not measured: each libstdc++ node stores at least 40 bytes for an 8-byte value (Section~\ref{sec1.1}), so its memory is at least five times that of the vector.

\subsection{Sorting Performance}\label{sec4.4}
Table~\ref{tab:speedup_ordenamiento} reports speedup of SuccinctSortedArray Build+Sort
relative to the best sequential competitor per row ($> 1$: SSA is faster).

\begin{table}[ht]
\centering
\small
\caption{Speedup of SSA (construction plus sorting) over the best competitor. $n=2^{32}$ for 8-byte values and $2^{27}$ for wider ones. Speedup~$>1$: SSA faster.}
\label{tab:speedup_ordenamiento}
\begin{tabular}{llrlrr}
\toprule
Distribution & Value width & SSA (ms) & Best competitor & Competitor (ms) & Speedup ($\times$) \\
\midrule
\multirow{4}{*}{full-uniform}
  & 8\,B  & 68553.4  & \texttt{ips4o}   & 103216.0 & 1.51 \\
  & 16\,B & 13579.3  & \texttt{pdqsort} &   4024.2 & 0.30 \\
  & 24\,B & 20057.8  & \texttt{pdqsort} &  15235.4 & 0.76 \\
  & 32\,B & 19045.1  & \texttt{pdqsort} &  15318.6 & 0.80 \\
\midrule
\multirow{4}{*}{right-skewed}
  & 8\,B  &105843.0  & \texttt{ips4o}   &  99577.5 & 0.94 \\
  & 16\,B & 13385.6  & \texttt{pdqsort} &   3942.1 & 0.29 \\
  & 24\,B & 21292.6  & \texttt{pdqsort} &  16489.5 & 0.77 \\
  & 32\,B & 20074.2  & \texttt{pdqsort} &  16806.8 & 0.84 \\
\midrule
\multirow{4}{*}{byte-uniform}
  & 8\,B  &134895.0  & \texttt{ips4o}   &  84301.8 & 0.62 \\
  & 16\,B &  9744.1  & \texttt{pdqsort} &   3721.0 & 0.38 \\
  & 24\,B & 23456.1  & \texttt{pdqsort} &  32556.9 & \textbf{1.39} \\
  & 32\,B & 28613.8  & \texttt{pdqsort} &  40723.6 & \textbf{1.42} \\
\midrule
\multirow{4}{*}{Pareto}
  & 8\,B  & 91457.2  & \texttt{ips4o}   &  40829.8 & 0.45 \\
  & 16\,B &  4477.7  & \texttt{pdqsort} &   1852.3 & 0.41 \\
  & 24\,B &  5962.5  & \texttt{pdqsort} &  26298.0 & \textbf{4.41} \\
  & 32\,B &  7247.4  & \texttt{pdqsort} &  36238.8 & \textbf{5.00} \\
\bottomrule
\end{tabular}
\end{table}

For 8-byte values, \texttt{ips4o} is the fastest competitor and SSA is faster only under full-uniform ($1.51\times$); in the other distributions it is 0.45--0.94$\times$. With 16-byte values SSA is slower than \texttt{pdqsort} in all distributions (0.29--0.41$\times$); we did not isolate the cause, but a 128-bit integer is compared with a few native instructions, which favors comparison sorters. For 24 and 32 bytes SSA is slower under full-uniform and right-skewed (0.76--0.84$\times$), where almost all elements occupy the full width, and faster under byte-uniform ($1.39$--$1.42\times$) and Pareto ($4.41$--$5.00\times$). In the latter, most 32-byte elements occupy only 1--2 bytes and SSA sorts each bucket with as many radix passes as its width. The competitors move full 24--32 byte records in every pass; we did not isolate the contribution of this effect.

\subsection{Dynamic Operations}\label{sec4.5}

We compare SuccinctSortedArray (SSA) against a sorted \texttt{std::vector} and \texttt{std::multiset}, using 8-byte values, the four distributions of Section~\ref{sec4.1} and $n$ from $2^{10}$ to $2^{23}$. In \emph{insertion from empty}, elements are inserted one by one into an empty structure; SSA uses a fixed $P=256$, since $n_b$ is not known in advance. The \texttt{std::multiset} is a red--black tree: a balanced binary search tree that is highly optimized for updates and performs insertions and deletions in $\mathcal{O}(\log n)$ time, which makes it a demanding baseline for dynamic operations.

In \emph{insertion on a built structure}, the structure is first built in bulk (with $P=\sqrt{n_b}$ for SSA) and random elements are then inserted. Deletion and search operate by value on the built structure, and indexed access is measured with random and with sequential positions. Each point averages 10\,000 operations over 5 repetitions after a warm-up. Construction starts from the same unsorted array: SSA classifies, sorts and partitions it; the vector copies and sorts it with \texttt{std::sort}; the multiset inserts its $n$ elements. Latencies are in ns per operation, and construction in ns per element.
Table~\ref{tab:operaciones_vs_vector} summarizes all operations at $n=2^{23}$ and Table~\ref{tab:scaling} shows how they scale with $n$.

\begin{table}[ht]
\centering
\footnotesize\setlength{\tabcolsep}{3pt}
\caption{Latency of dynamic operations at $n=2^{23}$ (8-byte values), in ns per operation
  (Build: ns per element). Ins.\ = insertion; Acc.\ = indexed access. Bold: best per
  column and distribution. ``--'': not applicable (Acc.) or not measured (Ins.\ from empty, vector).}
\label{tab:operaciones_vs_vector}
\begin{tabular}{llrrrrrrr}
\toprule
Distribution & Structure & Ins.\ (empty) & Ins.\ (built) & Delete & Search &
  Acc.\ rand. & Acc.\ seq. & Build \\
\midrule
\multirow{3}{*}{full-uniform}
  & SSA                          & \textbf{476} & 1\,083 & 1\,340 & 508 & 52.7 & 12.0 & \textbf{27.2} \\
  & \texttt{std::multiset}       & 885 & \textbf{954} & \textbf{1\,209} & 1\,370 & -- & -- & 907 \\
  & sorted \texttt{std::vector}  & -- & 860\,291 & 937\,989 & \textbf{423} & \textbf{5.0} & \textbf{0.55} & 138 \\
\midrule
\multirow{3}{*}{byte-uniform}
  & SSA                          & \textbf{335} & \textbf{547} & \textbf{635} & \textbf{298} & 48.2 & 10.3 & \textbf{24.0} \\
  & \texttt{std::multiset}       & 955 & 974 & 1\,325 & 795 & -- & -- & 1\,078 \\
  & sorted \texttt{std::vector}  & -- & 743\,822 & 743\,452 & 313 & \textbf{4.4} & \textbf{0.55} & 134 \\
\midrule
\multirow{3}{*}{Pareto}
  & SSA                          & \textbf{287} & \textbf{281} & \textbf{320} & \textbf{122} & 26.7 & 8.7 & \textbf{17.9} \\
  & \texttt{std::multiset}       & 635 & 487 & 758 & 678 & -- & -- & 806 \\
  & sorted \texttt{std::vector}  & -- & 844\,904 & 750\,522 & 204 & \textbf{5.0} & \textbf{0.55} & 116 \\
\midrule
\multirow{3}{*}{right-skewed}
  & SSA                          & \textbf{407} & \textbf{953} & \textbf{916} & 465 & 57.7 & 12.5 & \textbf{31.9} \\
  & \texttt{std::multiset}       & 926 & 990 & 1\,370 & 1\,352 & -- & -- & 952 \\
  & sorted \texttt{std::vector}  & -- & 817\,352 & 865\,229 & \textbf{376} & \textbf{4.9} & \textbf{0.55} & 137 \\
\bottomrule
\end{tabular}
\end{table}

\begin{table}[ht]
\centering
\footnotesize\setlength{\tabcolsep}{4pt}
\caption{Scaling with $n$ (full-uniform, 8-byte values). Ins.\ = insertion on a built
  structure (ns); Acc.\ = indexed access (ns); Build in ns per element. SSA, MS and Vec
  denote SuccinctSortedArray, \texttt{std::multiset} and the sorted \texttt{std::vector}.}
\label{tab:scaling}
\begin{tabular}{rrrrrrrrr}
\toprule
& \multicolumn{3}{c}{Ins.} & \multicolumn{2}{c}{Acc.\ rand.} & Acc.\ seq. &
  \multicolumn{2}{c}{Build} \\
\cmidrule(lr){2-4}\cmidrule(lr){5-6}\cmidrule(lr){7-7}\cmidrule(lr){8-9}
$n$ & SSA & MS & Vec & SSA & Vec & SSA & SSA & Vec \\
\midrule
$2^{10}$ & 98.7  & 90.0  & 98.0       & 12.4 & 0.52 & 12.1 & 23.6 & 21.3 \\
$2^{13}$ & 142   & 101   & 406        & 13.2 & 0.57 & 11.8 & 22.7 & 40.3 \\
$2^{16}$ & 192   & 140   & 3\,086     & 13.4 & 0.69 & 11.8 & 21.6 & 50.9 \\
$2^{20}$ & 351   & 577   & 52\,032    & 19.1 & 1.50 & 12.1 & 29.1 & 104 \\
$2^{23}$ & 1\,083 & 954  & 860\,291   & 52.7 & 5.0  & 12.0 & 27.2 & 138 \\
\bottomrule
\end{tabular}
\end{table}

\textbf{Insertion and deletion.} On a built structure, SSA's update latency grows slowly with $n$ (about $11\times$ from $2^{10}$ to $2^{23}$ in full-uniform, Table~\ref{tab:scaling}), whereas the sorted \texttt{std::vector} must shift $\mathcal{O}(n)$ elements and grows from about 98\,ns to 0.74--0.86\,ms. At $n=2^{23}$, SSA insertion costs 0.03\%--0.13\% of the vector's and deletion 0.04\%--0.14\%, and SSA overtakes the vector at about $n=2^{11}$. Against \texttt{std::multiset}, SSA is faster under the skewed distributions (with Pareto, $1.7\times$ in insertion and $2.4\times$ in deletion). Under full-uniform it is faster for $2^{17}\lesssim n\lesssim 2^{21}$ and within about 13\% at $n=2^{22}$--$2^{23}$. In insertion from empty, SSA is $1.9$--$2.9\times$ faster than \texttt{std::multiset} at $n=2^{23}$; it is also faster than on a built structure because it uses $P=256$ instead of $\sqrt{n_b}$, which is the trade-off of Section~\ref{sec4.2}.

\textbf{Search.} SSA is $2.7$--$5.6\times$ faster than \texttt{std::multiset} at $n=2^{23}$, whose pointer-based nodes cause cache misses. Against the sorted vector the result depends on the distribution. Under Pareto, where the bucket of the query restricts the search to a fraction of the elements, SSA takes $0.6\times$ the vector's time (122 vs.\ 204\,ns). Under full-uniform and right-skewed, where one bucket holds almost all elements, SSA is about $1.2\times$ slower, because of the two-level search (partition maxima, then the partition) and the computation of the global offset. Under byte-uniform both are similar.

\textbf{Indexed access.} This is the main disadvantage of SSA, and the vector is faster in every configuration. Sequential access is constant in $n$ (Table~\ref{tab:scaling}) (8.7--12.5\,ns from $2^{10}$ to $2^{23}$), as predicted by Theorem~\ref{thm:access}(a) while the jump table is valid, but it is $16$--$23\times$ slower than the vector (0.55\,ns), which performs a single address computation. Random access grows from 11--13\,ns to 27--58\,ns with $n$; the vector's random access grows in the same way (from 0.5 to about 5\,ns), which indicates that the increase is due to cache misses and not to the partition-location step. At $n=2^{23}$, random access is $5$--$12\times$ slower than the vector.

\textbf{Construction.} SSA builds in 18--32\,ns per element, almost independently of $n$, while the cost of the sorted vector grows from about 22\,ns at $n=2^{10}$ to 116--138\,ns at $n=2^{23}$. At $n=2^{23}$, SSA is $4.3$--$6.5\times$ faster than the vector and $30$--$45\times$ faster than \texttt{std::multiset}. For small $n$ ($2^{10}$) SSA is slower than the vector, due to the fixed cost of classification and of building the index.

\subsection{Energy efficiency}\label{sec4.6}
\begin{figure}[htbp]
\centering
\includegraphics[width=\textwidth]{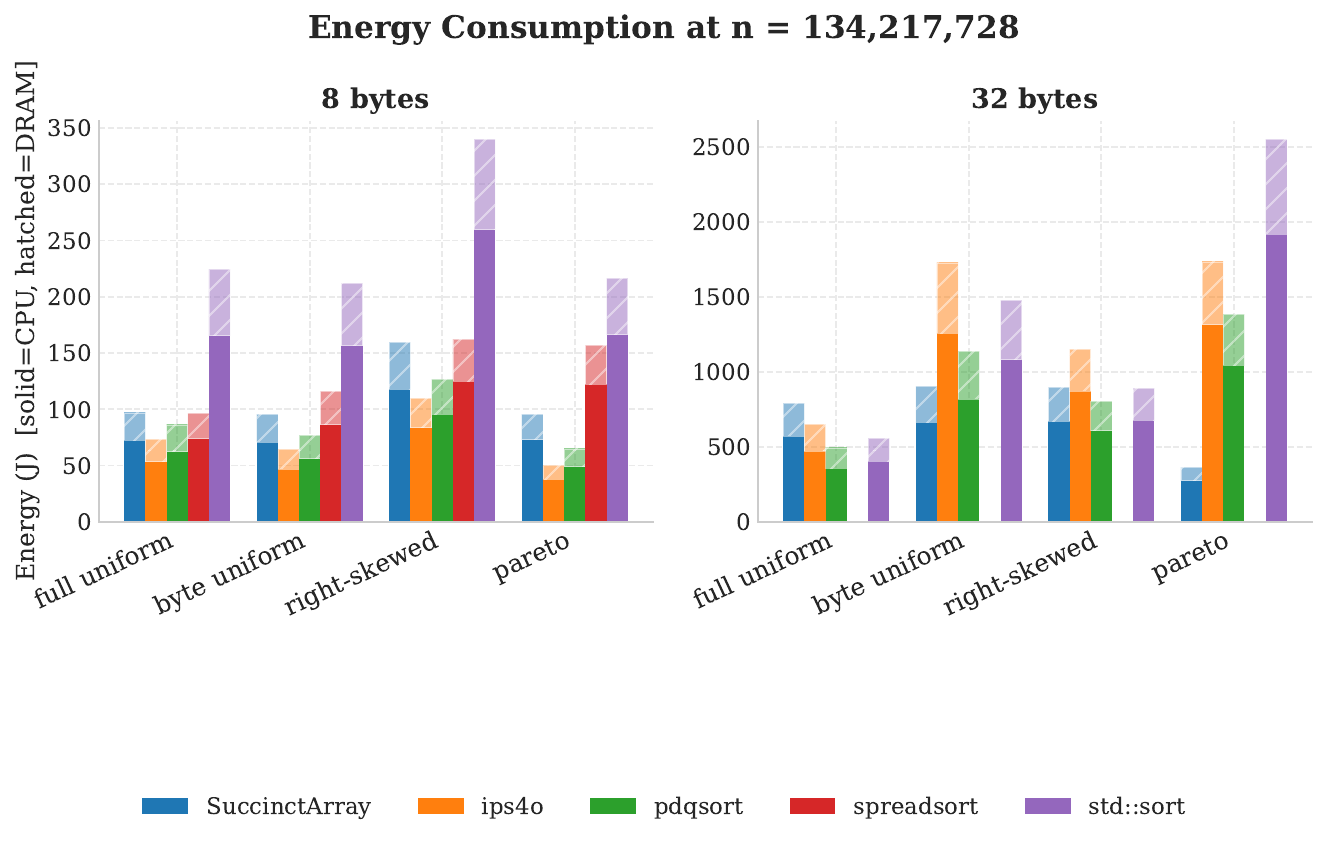}
\caption{Energy consumption (CPU, solid; DRAM, hatched) at $n = 134{,}217{,}728$ for
  full-uniform, byte-uniform, right-skewed, and Pareto distributions, 8 and 32 bytes.
  Compared against \texttt{ips4o}, \texttt{pdqsort}, \texttt{spreadsort}, and
  \texttt{std::sort}.}
\label{fig:energy}
\end{figure}

Energy was measured on a personal computer, and it tracks wall time closely, it is measured for the same task as in Section~\ref{sec4.4}: building from an unsorted array of $n=2^{27}$ elements. For SSA this includes classification, per-bucket radix sort and partitioning; for the competitors it is sorting the same array. For 32-byte values under byte-uniform and Pareto, SuccinctSortedArray consumes less energy than all competitors including \texttt{pdqsort}, which is consistent with fewer bytes being moved in memory. Figure~\ref{fig:energy} reports total CPU and DRAM energy at $n = 134{,}217{,}728$ across all four distributions.

\section{Discussion and limitations}\label{sec5}
\textbf{When the structure pays off.} The benefit depends on the width distribution and on $n$. When most values are narrow (Pareto, byte-uniform), memory drops well below that of a fixed-width vector and, from moderate $n$ on, below the static compressed baselines. When all values have the same width (full uniform), there is no compression and the metadata makes the structure slightly larger than a plain array (Table~\ref{tab:porcentaje_vector_n}); for small $n$ this overhead is larger.

\textbf{Time trade-offs.} On a built structure, updates are orders of magnitude cheaper than in a sorted \texttt{std::vector} and comparable to \texttt{std::multiset} (Section~\ref{sec4.5}), but indexed access, and search when a single bucket holds most elements, are slower than in a contiguous array. For sorting, working at each bucket's effective width helps most with wide values under skewed distributions; for 8-byte values the specialized sorters are faster in most configurations (Section~\ref{sec4.4}).

\textbf{Limitations.}
\begin{itemize}
  \item \textbf{Unsigned integers only:} Proposition~\ref{prop:preordering} holds for the unsigned interpretation of the keys. Signed integers and floating-point  numbers can be mapped to unsigned keys with an order-preserving transformation, but then their effective width no longer reflects their magnitude, so width-based compression requires a different bucketing scheme.
  \item \textbf{No gain on homogeneous data or small $n$:} If all elements share the same effective width there is no compression, and for small $n$ the metadata can outweigh the savings.
  \item \textbf{Update bound:} $\mathcal{O}(\sqrt{n_b})$ is asymptotically weaker than the $\mathcal{O}(\log n)$ of balanced trees and PMAs. The $n_b/P$ term comes from the flat partition index; a balanced tree over the partitions would reduce a split or merge to $\mathcal{O}(P+\log n_b)$.
  \item \textbf{Fixed $P$:} $P$ is chosen when a bucket is built, so the bounds that assume $P=\Theta(\sqrt{n_b})$ require rebuilding the bucket, an operation invoked by the user, when $n_b$ changes by a constant factor (Remark~\ref{rem:rebuild}).
  \item \textbf{Implementation complexity:} The structure is more complex than a sorted array, which increases maintenance cost and the risk of edge-case bugs.
\end{itemize}

\section{Conclusion}\label{sec6}

We have presented SuccinctSortedArray, a dynamic sorted structure for unsigned integers of up to 256 bits that is built from an unsorted array and stores each value in the bytes it needs. Construction takes $\mathcal{O}(n\bar{w})$ time instead of the $\mathcal{O}(n\,b_{\max})$ of a fixed-width radix sort. Membership queries take $\mathcal{O}(\log n_b)$ time, indexed access takes $\mathcal{O}(1)$ time while the jump table is valid and $\mathcal{O}(\log(n_b/P))$ time otherwise, and updates move at most $\mathcal{O}(P)$ records, which gives $\mathcal{O}(\sqrt{n_b})$ amortized time for $P=\Theta(\sqrt{n_b})$ as long as $P$ remains of that order (Remark~\ref{rem:rebuild}). This choice of $P$ minimizes our upper bound on the worst-case update cost; it is not a lower bound for the problem.

To our knowledge, no existing structure combines these properties for keys wider than a machine word (Table~\ref{tab:comparison}). The compressed representations we compared against are restricted to 64-bit values, and the classical dynamic sorted structures store every element at the maximum width. SuccinctSortedArray extends width-adaptive storage to integers of up to 32 bytes, which covers hash digests, UUIDs and the 256-bit words of blockchain virtual machines.

In the experiments, memory use follows the width distribution: under skewed distributions the structure uses far less space than a fixed-width vector and, from moderate $n$, less than the static compressed baselines (compared at 8 bytes), which cannot be updated. Sorting wide values benefits from working at each bucket's effective width, while for 8-byte values specialized sorters remain faster in most configurations. On a built structure, updates cost orders of magnitude less than in a sorted \texttt{std::vector} and are comparable to \texttt{std::multiset}, with much less memory (Section~\ref{sec4.3}). The main limitations are slower indexed access and a weaker asymptotic update bound than balanced trees (Section~\ref{sec5}).

Although our implementation supports integers of up to 256 bits, the design extends directly to wider integers by increasing $b_{\max}$. Compared with the static baselines, SSA uses less memory in all compressible distributions from $n=2^{18}$ (Table~\ref{tab:porcentaje_vector_n}) and sorts 24- and 32-byte values up to $5\times$ faster than the fastest competitor under skewed distributions (Table~\ref{tab:speedup_ordenamiento}). Updates cost 0.03--0.14\% of those of a sorted vector (Table~\ref{tab:operaciones_vs_vector}). Finally, although we use $P=\sqrt{n_b}$ for its low overhead, a constant $P=2^8$ gives faster updates at $n=10^7$ ($\approx 3.8\times$) for about 3\% more memory (Table~\ref{tab:k_resumen}).

\textbf{Future work.} Future work consists of improvements to the structure itself. The first is sorting: reducing construction time, where specialized sorters are still faster for 8- and 16-byte values, determining which sorting algorithm is best for each bucket according to its width and size, and making construction more energy-efficient. The second is CPU parallelism: buckets are independent, so they can be built and sorted concurrently. The third is a richer set of options for the structure, starting with an automatic rebuild that re-tunes $P$ when $n_b$ doubles or halves, so that the $\mathcal{O}(\sqrt{n_b})$ bound holds over the whole life of the structure (Remark~\ref{rem:rebuild}).The fourth is an extension to signed integers and floating-point numbers, which would broaden the structure beyond non-negative integers to real-valued data. Other possible extensions are a balanced tree over the partitions, which would reduce the cost of a split or merge to $\mathcal{O}(P+\log n_b)$.

\backmatter

\bmhead{Acknowledgements}
This research was supported by ANID FONDECYT grant \#1261152. The authors thank the Instituto de Inform\'atica, Universidad Austral de Chile, for access to the LOGEN computing node.

\section*{Declarations}
\begin{itemize}
    \item \textbf{Funding:} This research was supported by ANID FONDECYT grant \#1261152.
    \item \textbf{Conflict of interest:} The authors declare no competing interests.
    \item \textbf{Ethics approval and consent to participate:} Not applicable.
    \item \textbf{Consent for publication:} Not applicable.
    \item \textbf{Data availability:} All datasets are synthetic and can be regenerated with the benchmark code listed under Code availability.
    \item \textbf{Materials availability:} Not applicable.
    \item \textbf{Code availability:} Source code and benchmarks are available at
    \url{https://github.com/CarolinaObreque/succinctSortedArray}.
    \item \textbf{Author contribution:} C.O.\ designed and implemented the structure, ran the experiments, and drafted the manuscript. H.F.\ supervised the project and contributed to the theoretical analysis. H.F.\ and C.N.\ revised the manuscript and provided feedback.
\end{itemize}

\bibliography{sn-bibliography}

\end{document}